\documentclass{aastex701}
\usepackage{natbib}
\usepackage{bm}
\usepackage{graphicx}
\usepackage{comment}
\usepackage[utf8]{inputenc}
\usepackage[english]{babel}
\usepackage{booktabs}
\usepackage{lineno}
\usepackage{changepage}

\shorttitle{JWST/NIRCam imaging of NGC~2440}
\shortauthors{Kastner et al.}

\begin{document}

\title{The anatomy of the multipolar planetary nebula NGC 2440: a JWST/NIRCam imaging study}


\correspondingauthor{Joel Kastner}
\email{joel.kastner@rit.edu}

\author[0000-0002-3138-8250]{Joel H. Kastner}
\affiliation{Center for Imaging Science, 
  Rochester Institute of Technology, Rochester NY 14623, USA; joel.kastner@rit.edu}
\affiliation{School of Physics and Astronomy, 
  Rochester Institute of Technology} 
\affiliation{Laboratory for Multiwavelength Astrophysics, 
  Rochester Institute of Technology}
\email{joel.kastner@rit.edu}

\author[0000-0002-1042-235X]{Paula Moraga Baez} 
\affiliation{Department of Physics \& Astronomy, Western University, London, ON N6A 3K7, Canada}
\email{pmoragab@uwo.ca}

\author[0000-0002-6752-2909]{Rodolfo Montez Jr.}
\affiliation{Center for Astrophysics $|$ Harvard \& Smithsonian, Cambridge, MA 02138, USA}
\email{rodolfo.montez.jr@cfa.harvard.edu}

\author[0009-0005-4226-0964]{Anika Kumar}
 \affiliation{School of Physics and Astronomy, 
  Rochester Institute of Technology} 
\affiliation{Laboratory for Multiwavelength Astrophysics, 
  Rochester Institute of Technology}
  \email{ak8532@rit.edu}

\author[0000-0002-0004-1422]{Ryan W. Butler}
\affiliation{Adirondack Sky Center \& Observatory, Tupper Lake, NY 12986, USA}
\affiliation{School of Physics and Astronomy, 
  Rochester Institute of Technology} 
\affiliation{Laboratory for Multiwavelength Astrophysics, 
  Rochester Institute of Technology}
\email{rwb5439@rit.edu}

\author[0000-0002-3139-3201]{Bruce Balick} 
\affiliation{Department of Astronomy, University of Washington, Seattle, WA 98195, USA} 
\email{balick@uw.edu}

\author[0000-0002-5529-5593]{Mikako Matsuura}
\affiliation{Cardiff Hub for Astrophysics Research and Technology (CHART), School of Physics and Astronomy, Cardiff University,
The Parade, Cardiff CF24 3AA, UK}
\email{matsuuram@cardiff.ac.uk}

\author[0000-0001-9187-3605]{Jeyhan Kartaltepe}
\affiliation{School of Physics and Astronomy, 
  Rochester Institute of Technology} 
\affiliation{Laboratory for Multiwavelength Astrophysics, 
  Rochester Institute of Technology}
\email{jsksps@rit.edu}

\begin{abstract}
We present a JWST/NIRCam imaging study of near-IR Br$\alpha$, [Fe~{\sc ii}], H$_2$, and PAH emission from the much-scrutinized multipolar planetary nebula (PN) NGC 2440. The images reveal, in vivid detail, the main structural components of NGC 2440. These components consist of a molecule- and dust-rich core region, featuring a fragmented equatorial torus and orthogonal lobes traced by H$_2$ and PAH emission; two main (wide and narrow) lobe pairs, the wide lobe pair featuring energetic, [Fe~{\sc ii}]-bright shocks, and the narrow lobe pair evidently carved by fast-moving, molecule- and dust-rich bullets (knots) at the lobe tips; and a surrounding, spherical, H$_2$- and PAH-emitting halo, with superimposed, large-scale, equatorially directed outflow. 
We propose a sequence of mass loss events that likely describe NGC 2440's ongoing structural evolution, beginning with formation of the halo and large-scale equatorial outflow, followed by ejection of the torus and inner lobe system, and, finally, formation of the two prominent lobe pairs via fast, collimated outflows. The severe misalignments of these system elements make obvious that this sequence has involved profound changes in outflow orientation. NGC 2440 thus joins the list of well-studied, dusty, molecule-rich bipolar/multipolar PNe whose rapidly evolving, jet-carved structures implicate the gravitational influence of an interacting companion star whose presence has yet to be revealed, either directly or indirectly. 

\end{abstract}


\section{Introduction} \label{sec:intro}

Planetary nebulae (PNe) are the ejected, ionized envelopes of the asymptotic giant branch (AGB) descendants of intermediate-mass (1--8 $M_\odot$) stars en route to their final fates as white dwarfs. However, despite their origins as quasi-spherical AGB envelopes, many or perhaps most PNe are observed to be highly nonspherical. Indeed, a
significant fraction exhibit multiple axes of symmetry, with multiple pairs of rarefied lobes or bubbles distributed over a wide range of position angles on the sky \citep[e.g.,][and references therein]{Sahai2000,Sahai2011,Wen2024}. The morphologies of these so-called multipolar PNe are strongly suggestive of nebular shaping processes involving a sequence of high-velocity collimated outflows that have changed direction over time, perhaps abruptly. The presence of one or more close, interacting companion stars is often invoked to explain complex PN morphologies involving misaligned outflows \citep[e.g.,][and references therein]{DeMarco2022,Aller2024}. However, the physical processes that result in the formation of multipolar PNe remain very poorly understood \citep[][and references therein]{Kwok2026}. 

The PN NGC 2440 is among the brightest, best-resolved, and best-studied multipolar PNe and, hence, stands as a key object for investigations aimed at understanding the origin and evolution of such objects. The identification and characterization of the PN's two main lobe pairs (one wide and one narrow) and a possible surrounding, round shell date to the mid-1970's \citep[][]{KalerAller1974}. \citet{Lopez1998} carried out the first detailed morpho-kinematic study of the nebula, via analysis of long-slit spectroscopy of H$\alpha$ and lines of [N~{\sc ii}] and [O~{\sc iii}]. That study isolated NGC 2440's two main lobe systems, with axes of symmetry lying along position angles (PAs) 85$^\circ$ (wide lobe pair) and 35$^\circ$ (narrow lobe pair), the latter pair capped by [N~{\sc ii}]-bright knots. \citet{Lopez1998} also identified a system of inner (core) knots indicative of a third collimated outflow oriented along PA 60$^\circ$ \citep[see Fig.~4 of][]{Lopez1998}. Their analysis of the long-slit spectroscopy yielded lobe expansion velocities of $\sim$150--250 km s$^{-1}$ as well as evidence for a central torus, corresponding to the core knot region, expanding at $\sim$20 km s$^{-1}$. 

Literature distance estimates for NGC 2440 range from 0.8 kpc to 2.2 kpc, with a recent estimate of $D=1.0$ kpc that is based on a Gaia-recalibrated H$\beta$ surface brightness vs.\ distance relation for PNe \citep[][and references therein]{Moraga2026}. Here, we adopt a more conservative distance estimate, $D=1.6$ kpc \citep[][]{Miller2019}. This estimate, which is consistent with the distance of $1.8\pm0.5$ kpc found via the morpho-kinematic study of \citet[][]{Lago2016} described below, was obtained by \citet[][]{Miller2019} from nebular excitation modeling that also yielded basic properties of the PN's central star (CSPN): namely,  an effective temperature of $T_{eff}\sim170$~kK and luminosity of $L_\star\sim 500 L_\odot$, and progenitor and present-day masses, respectively, of $\sim$2.8~$M_\odot$ and $\sim$0.7~$M_{\odot}$. This high estimated CSPN temperature lies within the range of values of $T_{eff}$ obtained in various other nebular modeling studies (i.e., $\sim$110--210 kK), although the CSPN luminosity found by \citet[][]{Miller2019} is quite low relative to other estimates \citep[which span the range $\sim$1200--4300 $L_\odot$; see Table 9 in][and references therein]{Miller2019}.

\citet{Lago2016} presented a detailed morpho-kinematic (SHAPE) model of NGC 2440, describing the 3D orientations of the two main lobe systems lying along PAs 85$^\circ$ and 35$^\circ$ and the apparent disruption of the PN's central torus. They found inclination angles of 27$^\circ$ and $-$5$^\circ$ for the wide (former) and narrow (latter) lobe pair, respectively, and an inclination of 27$^\circ$ for the axis of symmetry of the core (torus) region. Their derived inclination for the wide lobe pair is consistent with that of \citet{Schwarz2008} and suggests a dynamical age for this lobe pair of $\sim$1600 yr \citep[correcting the dynamical age inferred by][to our assumed distance of 1.6 kpc]{Moraga2026}. The formation timescale of the narrow lobe pair is far more uncertain, as a consequence of its inferred low (nearly plane-of-sky) inclination; but given its angular size and outflow velocity are similar to those of the wide lobe pair \citep{Lago2016}, one might reasonably conclude the two lobe pairs are of similar dynamical age.  

Optical spectroscopic observations have long established that NGC 2440 is an unusually high-excitation PN \citep[e.g.,][and references therein]{Aller1968}. The nebula displays a large array of bright (permitted and forbidden) high-ionization-state lines ([Ne {\sc v}], [O {\sc iii}] He {\sc ii}, etc.) in addition to the lower-ionization shock tracers (e.g., [N {\sc ii}]) employed in the aforementioned kinematic studies \citep[see, e.g., Table 3 in][]{Dufour2015}. 
The abundance pattern of NGC 2440 revealed in these optical spectroscopic studies also marks the nebula as a classical Type I (N-rich) PN \citep[e.g.,][and refs.\ therein]{Lopez1998,Dufour2015}. 

As is the case for many Type I PNe, NGC 2440 is also rich in molecular gas and dust \citep[see, e.g.,][and refs.\ therein]{Moraga2026}. 
Early near-IR imaging of NGC 2440 \citep{Latter1995,Kastner1996} revealed bright H$_2$ emission from the core knot region and fainter emission from the knots at the tips of the narrow (PA $\sim$35$^\circ$) lobe pair as well as the PN halo. \citet{Mata2016} presented Spitzer/IRS spectroscopy in the 5--15 $\mu$m range, showing detections of multiple H$_2$ lines and 11.3 $\mu$m PAH emission as well as forbidden lines of high-ionization species (e.g., [N~{\sc v}], [Ar~{\sc iii}]). Single-dish and interferometric (ALMA) mm-wave line surveys have established the rich molecular chemistry of NGC 2440, via detections of CO, CN, HCN, and HCO$^+$ (in both $^{12}$C and $^{13}$C isotopologues) as well as HNC and SO \citep[][]{Huggins1996,Schmidt2016,Ziurys2020,Moraga2026}. 

The distribution and kinematics of CO emission from NGC 2440, as detailed in the ALMA mapping of \citet{Moraga2026}, reveal the nebula's ragged, dense central torus as well as what appears to be a pair of fragmented outflow lobes at perpendicular orientation. This molecular torus+outflow system at the nebular core lies along PA $\sim60^\circ$, i.e., the same PA as the interior outflow tentatively identified by \citet[][]{Lopez1998}. \citet{Moraga2026} found that the ejection of the molecular torus of NGC 2440 likely predated the formation of its optically bright multi-lobe system. Presumably all of these collimated mass ejection events were preceded by the progenitor AGB star's ejection of the envelope material that now forms the PN's surrounding, quasi-spherical halo. Apart from an investigation of potential examples of PN-ISM interactions by \citet{RamosLarios2009}, however, the origin and structure of the PN's halo have received considerably less attention than the lobes themselves.

Subarcsecond-resolution Hubble Space Telescope (HST) and James Webb Space Telescope (JWST) emission-line imaging studies of multipolar PNe represent a key means to test models of the formation and evolution of highly structured PNe like NGC 2440, by tracing and disentangling their outflow-driven shocks and UV-driven photoionization \citep[e.g.,][]{Kastner2022,Moraga2023,Kastner2025b}. 
Here, we present such a narrow-band imaging study of the multipolar PN NGC 2440, conducted with the Near-Infrared Camera (NIRCam) aboard JWST. These JWST/NIRCam observations were obtained as part of the same Joint Chandra/JWST program that targeted the molecule-rich bipolar PN NGC 6537 \citep[see \S~\ref{sec:Chandra} and][]{Kastner2025b}. In \S 2 we describe the JWST near-IR and Chandra X-ray imaging observations and the archival HST and ALMA data. Overviews of the main results of the JWST/NIRCam and Chandra imaging of NGC 2440 are presented in \S~3. In \S~4, we present our analysis of the JWST/NIRCam images, including construction and interpretation of emission-line ratio and dust feature images and image overlays, as well as constraints on the PN central star's spectral energy distribution and proper motion. A discussion of the various elements of NGC 2440's complex lobe and halo systems, as revealed by the JWST and archival HST and ALMA imaging --- and the implications of these structures for the origin and evolution of the nebula --- is presented in \S 5. We present a summary and conclusions in \S~6.

\section{Observations} \label{sec:obs}

\subsection{JWST}\label{sec:JWSTobs}
JWST/NIRCam images of NGC 2440 were obtained on 30 October 2024 under JWST PID 4571 (PI: J.~Kastner). Filter choices and observing parameters were the same as for that PN. Summarizing,  images were obtained with NIRCam through filters F164N, F212N, F356W, and F405N, so as to isolate [Fe {\sc ii}] 1.64 $\mu$m, H$_2$ S(1) 1$–$0 2.12 $\mu$m, PAH 3.28 $\mu$m, and Br$\alpha$ 4.05 $\mu$m emission lines and features. The (four) images were obtained in short + long wavelength channel pairs via (two) dithered
observations, each employing SHALLOW2 readout
with six groups per integration, one integration per
exposure, and INTERMODULEX dithering with eight primary
dithers. The resulting exposure
times were 2319 s per filter.
Images presented here, consisting of fully calibrated exposures and final mosaicked
images for the dithered image sequences through each of the
four filters, were initially generated via version 2024\_2b of the JWST Science Data Processing subsystem, 
Version 1.15.1 of the JWST Science Calibration Pipeline, and Calibration Reference Data System pipeline mapping (CRDS pmap) 1293. 

Unlike the JWST/NIRCam observations of NGC 6537 \citep{Kastner2025b}, neither image saturation nor systematic astrometric errors are apparent in these standard-pipeline-processed JWST/NIRCam images of NGC 2440. However, the initial pipeline-processed images (especially the narrow-band F164N, F212N, and F405N images) suffered from $1/f$ noise\footnote{see {\tt https://jwst-docs.stsci.edu/known-issues/1-f-noise}} and other minor artifacts. To suppress these artifacts, we reprocessed the images using tools developed for the JWST Cycle 3 Pure Parallel NIRCam WFSS program POPPIES \citep[PIs: J. S. Kartaltepe and M. Rafelski, JWST-GO-5398;][]{Kartaltepe2024}. The POPPIES custom reduction pipeline is based on the CEERS reduction framework \citep{Bagley2023}, with modifications to address the unique characteristics of pure-parallel observations and optimize the reduction for that dataset. The pipeline processes raw NIRCam images using JWST Calibration pipeline version 1.7.2 and CRDS pmap 0989, with additional custom corrections to remove artifacts such as snowballs and wisps in addition to $1/f$ noise. Details concerning the POPPIES pipeline, including artifact removal, can be found in Kumar et al.\ (2026, in preparation) and \cite{Bagley2023}.

As with standard JWST Science Data Processing and Science Calibration pipeline processing, the POPPIES pipeline outputs astrometrically and photometrically calibrated mosaicked images. The POPPIES processing methodology utilizes the JWST/HST Alignment Tool \citep[JHAT;][]{Rest2023_jhat} to verify image astrometric alignment, while image photometric calibrations were verified via comparison with standard pipeline products as well as aperture photometry of field stars included in the 2MASS Point Source Catalog\footnote{\tt https://irsa.ipac.caltech.edu/Missions/2mass.html}.

\subsection{Chandra X-ray Observatory}\label{sec:Chandra}

Chandra X-ray Observatory X-ray imaging of NGC 2440 was obtained under the same joint Chandra–JWST program that targeted NGC 6537 \citep[Cycle 25, PID 25200170; PI: J. Kastner;][]{Kastner2025b}. As for NGC 6537, we observed NGC 2440 using Chandra's High Resolution Camera imaging array (HRC-I), so as to maximize sensitivity to soft ($\lesssim$1 keV) X-rays\footnote{As of Cycle 25, the soft X-ray sensitivity  of Chandra's Advanced CCD Imaging Spectrometer had declined to the point where it is now impractical to attempt to image shocked plasma in PNe, given the characteristic plasma temperatures are a few MK \cite[e.g.,][]{Kastner2012}}. Seven exposures ranging from $\sim$6 ks to $\sim$14 ks were obtained between 2024 April and 2025 April (ObsIDs 28001,
28732, 28733, 28734, 28735, 30560, and 30909), for a total Chandra/HRC-I exposure time of 75.24 ks. The event data from each exposure were processed through the Chandra X-ray
Center’s standard Chandra/HRC-I processing pipeline (version 10.13). To mitigate the effects of cosmic rays, a hyperbolic screening algorithm \citep{Kraft2018} was applied to each pipeline-processed event file, and the seven exposures were then merged. The resulting cosmic-ray-screened and merged (75.24 ks) exposure yielded no detection of X-rays above the background within the area spanned by the NGC 2440 nebula in the JWST images (see Section~\ref{sec:JWSTresults}). We discuss the significance of the X-ray nondetection of NGC 2440 in Section~\ref{sec:ChandraResults}.

\subsection{Archival HST and ALMA observations}\label{sec:archivalData}

As in the \cite{Kastner2025b} study of NGC 6537, we have made use of archival data from HST and ALMA as
points of comparison with our new JWST/NIRCam near-IR
imaging of NGC 2440. The archival HST data analyzed here (see \S\S \ref{sec:JWSTresults}, \ref{sec:CSPN}) consist of WFPC2 images obtained in 2007, as part of HST program 11090 (PI: K.~S.~Knoll), through narrow-band filters F656N and F658N and broad-band filters F439W, F555W, F657W, and F814W.

The ALMA program of mm-wave molecular emission-line imaging targeting NGC 2440, including data acquisition and reduction, is described in detail in \citealt{Moraga2026}. Here, we make use of velocity-integrated ALMA 12-meter array 
of $^{12}$CO(2--1) line and 227 GHz continuum emission from NGC 2440 (see \S\S~\ref{sec:JWSTresults}, \ref{sec:nebularCore}).
These images have spatial resolution of $\sim$0.5$''$, comparable to (a factor $\sim$3 lower than) that of JWST/NIRCam at the longest wavelengths considered here.

\section{Results} \label{sec:results}

\subsection{JWST Near-infrared Imaging}\label{sec:JWSTresults}

\begin{figure}[h!]
    \includegraphics[width=\linewidth]{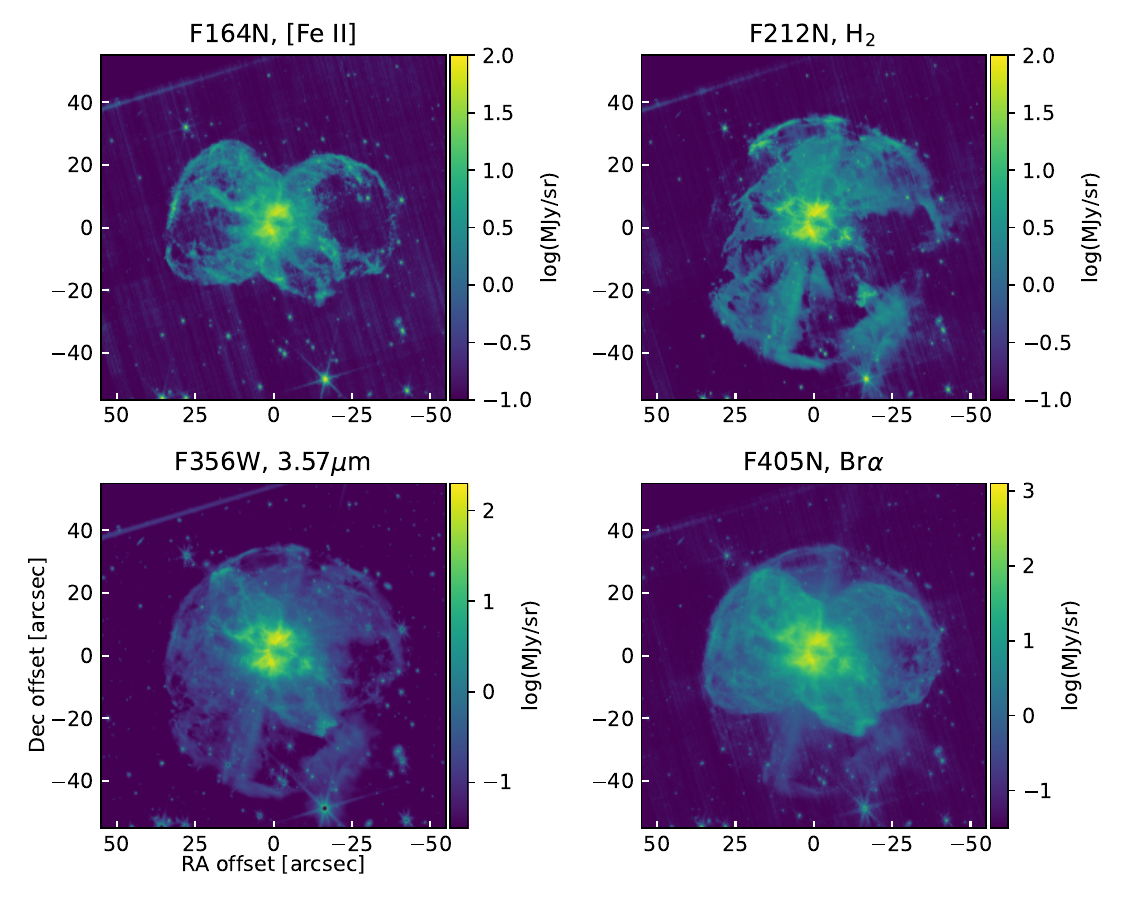}
    \caption{Logarithmic intensity renderings of the four individual astrometrically and photometrically calibrated JWST/NIRCam images of NGC 2440 after pipeline and custom processing (see \S~\ref{sec:JWSTobs}).RA and declination offsets are with respect to the position of the central star, which lies at RA, dec = 7:41:55.34, $-$18:12:31.12 (J2000). The color bars indicate image surface brightness in units of MJy ster$^{-1}$.} 
    \label{fig:fullFOV}
\end{figure}

\begin{figure}
    \includegraphics[width=0.99\linewidth]{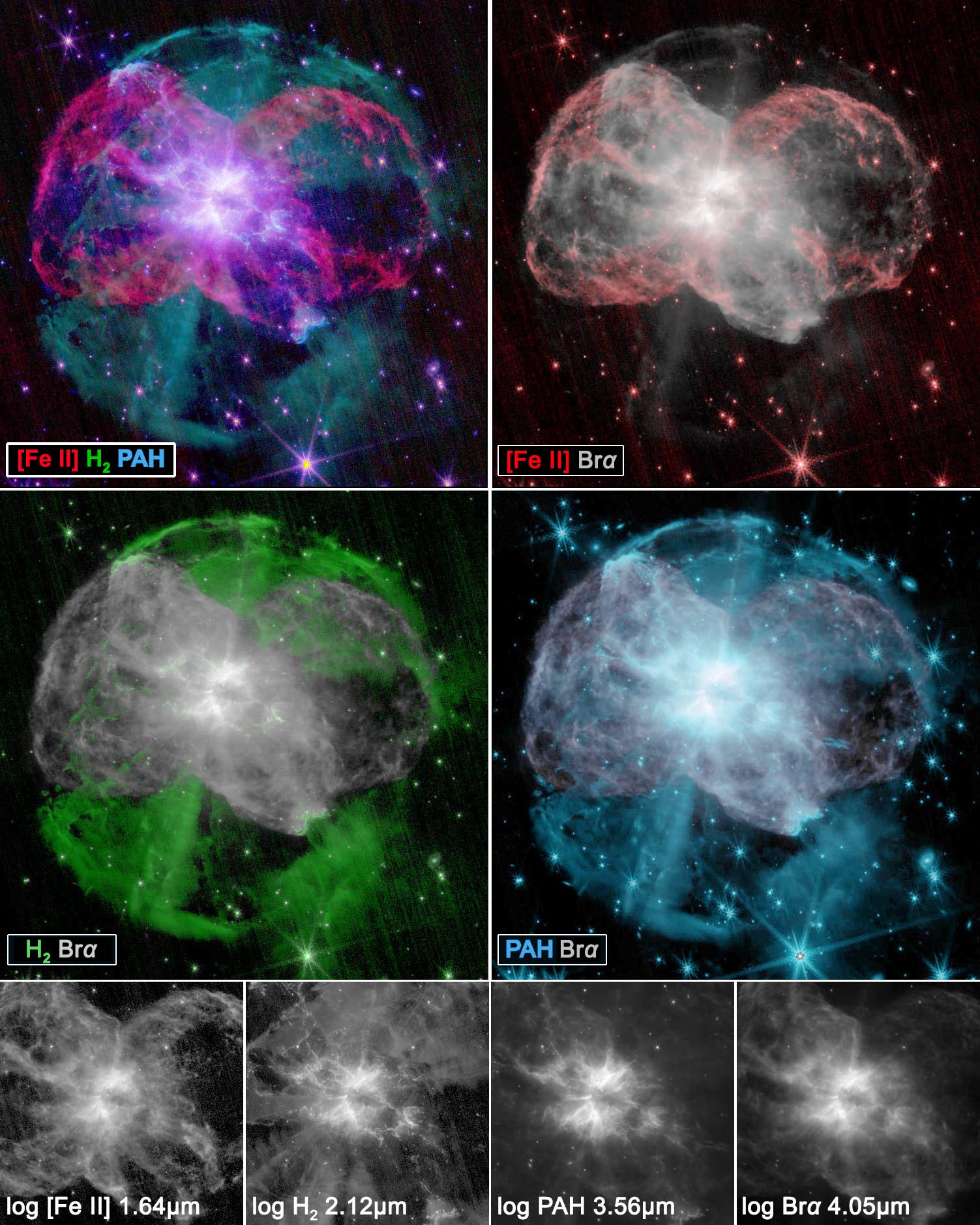}
    \caption{Various overlays of the four JWST/NIRCam images of NGC 2440, with overlay color coding as indicated in each panel. Logarithmic greyscale renderings of the central regions of the four images are displayed in the bottom four panels. See discussion in \S~\ref{sec:JWSTresults}.}
    \label{fig:Bruce_4panel}
\end{figure}

In Fig.~\ref{fig:fullFOV}, we present the four pipeline processed, astrometrically and photometrically calibrated JWST/NIRCam images of NGC 2440. The images are presented as color-on-B\&W overlays in Fig.~\ref{fig:Bruce_4panel}. In all four images, the brightest emission emanates from the inner, core regions of the nebula, i.e., within $\sim$5--10$''$ of the central star (see bottom panels of Fig.~\ref{fig:Bruce_4panel}). However, as we now describe, Fig.~\ref{fig:fullFOV} and Fig.~\ref{fig:Bruce_4panel} immediately make apparent the strikingly different nebular morphologies revealed by the images through four NIRCam filters. 

\begin{figure}[h!]
    \includegraphics[width=\linewidth]{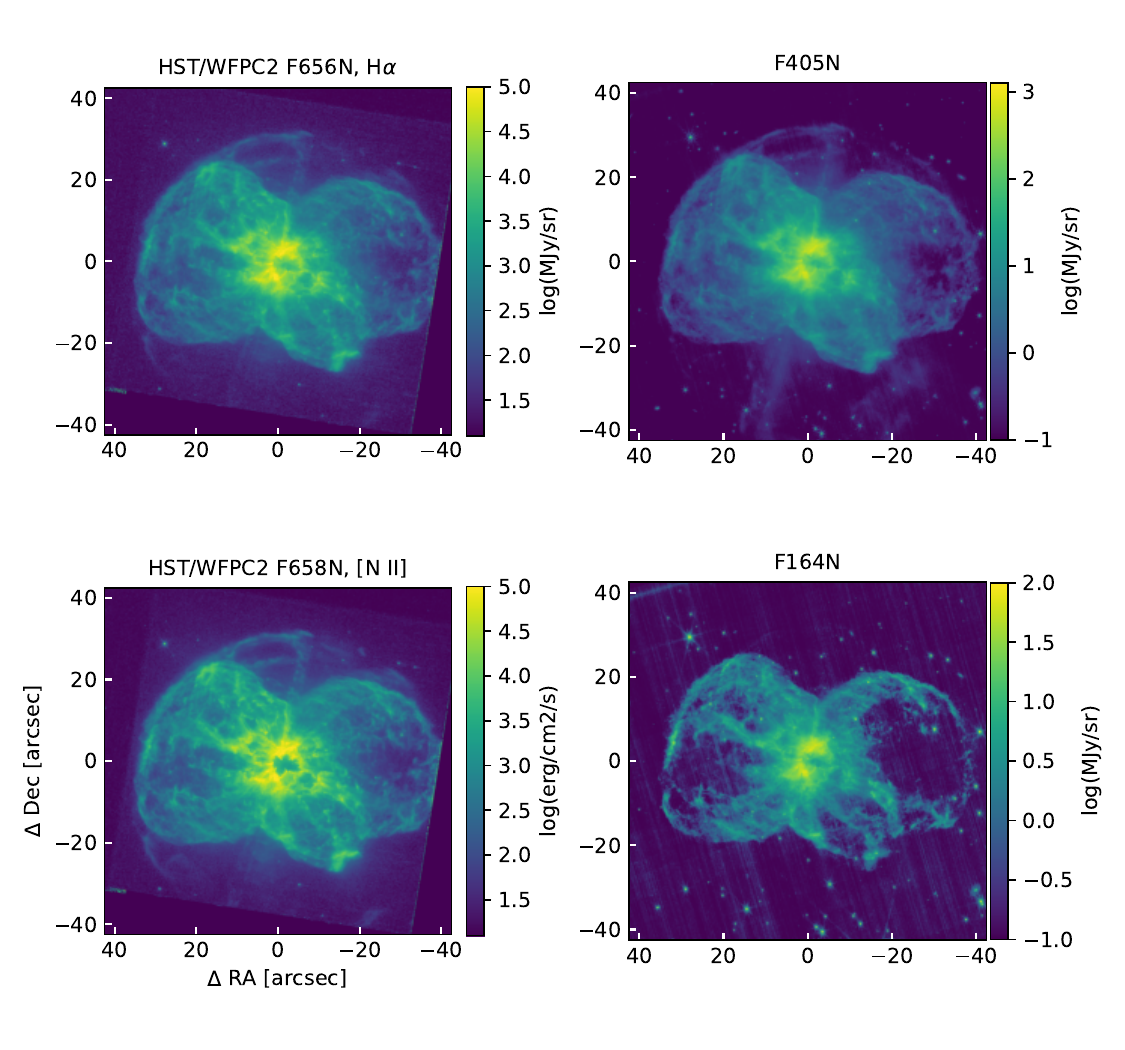}
    \caption{Comparisons of HST/WFPC2 and JWST/NIRCam images of NGC 2440 (left and right panels, respectively). The top and bottom panels display, respectively, images in H recombination lines and forbidden lines that are potential shock tracers.}
    \label{fig:HSTvsJWST}
\end{figure}

The F405N (Br$\alpha$) image (lower right panel of Fig.~\ref{fig:fullFOV}) is dominated by the two primary lobe systems oriented at PAs 85$^\circ$ and 35$^\circ$  --- hereafter referred to as the major and minor lobes, respectively --- with the PN's faint circular halo also faintly visible. In Br$\alpha$, the major lobes appear as symmetric bubbles with large ($\sim$60$^\circ$) opening angles, while the minor lobes appear both somewhat brighter and narrower (opening angles $\sim$30$^\circ$). Perhaps unsurprisingly, these morphological features of the JWST/NIRCam Br$\alpha$ image closely resemble those seen in archival HST/WFPC2 H$\alpha$ imaging, as is evident from the side-by-side comparison of the two H recombination line images in Fig.~\ref{fig:HSTvsJWST}.

Both primary lobe systems are also bright in the F164N (1.64 $\mu$m [Fe~{\sc ii}]) image (see top left panel of Fig.~\ref{fig:fullFOV}), albeit with stark differences in surface brightness with respect to the Br$\alpha$ image  (see top right panel of Fig.~\ref{fig:Bruce_4panel}). In particular, the [Fe~{\sc ii}] emission appears brightest along the walls of the lobes, i.e., the lobes appear hollow in [Fe~{\sc ii}]. In most of these respects, the [Fe~{\sc ii}] emission closely traces that of [N~{\sc ii}] (Fig.~\ref{fig:HSTvsJWST}). Notably, however, the faint circular halo faintly detected in the [N~{\sc ii}] and H recombination line images has no clear counterpart in [Fe~{\sc ii}] emission. 

In sharp contrast, the F212N (2.12 $\mu$m H$_2$) image (upper right panel of Fig.~\ref{fig:fullFOV}) is dominated by bright filamentary structure at the nebular core and the circular halo and associated large-scale radial structures surrounding and threading through the major and minor lobe systems (see lower left panel of Fig.~\ref{fig:Bruce_4panel}). Most of these features could also be discerned in early H$_2$ imaging \citep{Latter1995,Kastner1996}, but are here revealed in unprecedented detail as a result of the superior resolution and sensitivity of JWST/NIRCam. Apart from the knots at the tips of the minor lobes, which are conspicuous in H$_2$, the major and minor lobes are essentially absent from the H$_2$ image; indeed, the outer walls of the major lobes, as traced by both [Fe~{\sc ii}] and Br$\alpha$, correspond to conspicuous gaps in the circular outer H$_2$ halo. However, the compact, bright H$_2$ emission and knot system within $\sim$10$''$ of the nebular core, whose symmetry axis lies along PA $\sim$60$^\circ$, closely traces the inner torus/lobe system detected in ALMA mm-wave CO mapping \citep[see \S~\ref{sec:nebularCore} and][]{Moraga2026}. 

Finally, the broad-band 3.56 $\mu$m (F356W) image, which is aimed at obtaining a map of 3.3 $\mu$m PAH emission within NGC 2440, is dominated by the core region and the knots at the tips of the minor lobes (see lower left panel of Fig.~\ref{fig:fullFOV}); the surrounding, H$_2$-bright circular halo and its associated radial structures are also prominent in this image (see lower right panel of Fig.~\ref{fig:Bruce_4panel}). Indeed, in the F356W image --- unlike in the F212N (H$_2$) image --- the circular halo can be traced nearly around its full circumference. As we discuss below (\S~\ref{sec:PAHmap}), however, in addition to 3.3 $\mu$m PAH emission, the F356W image likely includes significant contributions from Pf$\gamma$ and Pf$\delta$ \citep{Casassus2000}, especially within the highly ionized nebular core and lobe systems. The various contrasts with the Br$\alpha$ (F405N) image are hence noteworthy. In particular, while the core region and minor lobes knots dominate the F356W image, the wide-opening-angle major lobe system, which is prominent in both Br$\alpha$ and [Fe~{\sc ii}] emission, is less apparent in the F356W image.

\subsection{Chandra X-ray Imaging} \label{sec:ChandraResults}

\subsubsection{Upper limits on X-ray emission from NGC 2440}\label{sec:XrayLimits}

As noted in \S~\ref{sec:Chandra}, the Chandra/HRC-I X-ray imaging observation of NGC~2440 yielded a nondetection, even after background event mitigation. As in the case of the Chandra/HRC-I nondetection of NGC~6537, as analyzed in \citet[][]{Kastner2025b}, we can use these Chandra/HRC-I X-ray data to place upper limits on the X-ray luminosities of soft, diffuse (extended) emission from the nebula as well as harder, point-like emission from the position of the PN's central star. One or both of these types of PN X-ray emission are observed in $\sim$30--40\% of PNe, and can shed light on wind-shock-heated nebular gas and (potentially) the corona of a companion to the PN progenitor star, respectively  \citep[][and references therein]{Kastner2012,Freeman2014,Montez2015}.

To obtain upper limits on the X-ray luminosities of diffuse and point-like sources within NGC~2440, we measured the background counts in the source-free, cosmic-ray-screened, 75 ks exposure Chandra/HRC-I image within a 40$''$ radius circular aperture near (but well off) the nebular emission imaged by JWST/NIRCam. Within this region, we recover 1540 events, for a background photon count rate of $4.0\times10^{-3}$ counts ks$^{-1}$ arcsec$^{-2}$. 
For our estimates of diffuse X-ray emission upper limits, we consider the regions of the nebula listed in Table~\ref{tbl:X-rayLimits}. 
These comprise circular or elliptical regions encompassing the three lobe systems previously mentioned --- i.e., the extended major and minor lobe systems (PAs $\sim$85$^\circ$ and $\sim$35$^\circ$) and the (PA $\sim$60$^\circ$) inner lobe region, each of which is discussed in detail in \S\S~\ref{sec:majorlobes}--\ref{sec:innerlobes}  --- 
and a circular region centered on the central star. For each region, we scaled the off-source background photon count rate ($4.0\times10^{-3}$ counts ks$^{-1}$ arcsec$^{-2}$) to the region area, so as to estimate a (region-specific) total background count rate and its (1$\sigma$) uncertainty, assuming Poisson photon counting. The resulting background counts and their uncertainties are listed in column 3 of Table~\ref{tbl:X-rayLimits}.
  
\begin{table}[]
    \caption{\sc Chandra/HRC-I Imaging of NGC 2440: X-ray Upper Limits}
    \centering
    \begin{tabular}{llccc}
    \hline
    Region & Shape, dimensions & Background count rate & $F_X^a$ & $L_X^a$\\
        &   & (ks$^{-1}$) & (erg cm$^{-2}$ s$^{-1}$) & (erg s$^{-1}$)\\
    \hline
    \hline
    Major Lobes & two circles, 20$''$ radii  & 10.1$\pm$0.4 & $<$$5\times10^{-14}$ & $<$$1.5\times10^{31}$ \\
    Minor Lobes & ellipse, 24$''$$\times$16$''$$^b$ & 4.8$\pm$0.3 & $<$$4\times10^{-14}$ & $<$$1.2\times10^{31}$\\
    Inner Lobes & ellipse, 10$''$$\times$4$''$$^b$ & 0.50$\pm$0.08 & $<$$1\times10^{-14}$ & $<$$3.6\times10^{30}$ \\
    Central Star & circle, 1$''$ radius & 0.01$\pm$0.01 & $<$$1\times10^{-15}$ & $<$$3.0\times10^{29}$ \\
    \hline
    \end{tabular}

    NOTES: a) 5$\sigma$ upper limits; b) semimajor, semiminor axes
    \label{tbl:X-rayLimits}
\end{table}

To convert the Poisson background count rate uncertainties to X-ray flux upper limits, we adopt the same approach and assumptions used for NGC 6537 \citep{Kastner2025b}. That is, we use the webPIMMS\footnote{\tt https://heasarc.gsfc.nasa.gov/cgi-bin/Tools/w3pimms/w3pimms.pl} spectral modeling tool and adopt APEC thermal plasma models with assumed plasma temperatures of 3 MK for diffuse emission from the nebular regions and 10 MK for the central star source.
We further assume an intervening absorbing column of $N_H = 1.5\times10^{21}$ cm$^{-2}$, based on the inferred extinction toward the central star \citep[$E(B-V)=0.27$;][]{Miller2019}. 

For these choices of parameters, we obtain the 5$\sigma$ upper limits on X-ray flux ($F_X$) and luminosity ($L_X$) listed in Table~\ref{tbl:X-rayLimits}. The upper limit on diffuse X-ray emission from the NGC 2440 major lobes, $L_{X,d} <1.5\times10^{31}$ erg s$^{-1}$, is similar to that found by \citet{Kastner2025b} for potential diffuse emission from the bipolar lobes of NGC 6537. As in the case of that nebula, the upper limit on $L_{X,d}$ for NGC 2440 is significantly lower than the diffuse emission luminosities measured for the (rare) cases of molecule-rich PNe that have been detected in X-rays thus far \citep{Kastner2012,Freeman2014}. 

The upper limit on point-like emission from the central star of NGC 2440, $L_{X,p} <3\times10^{29}$ erg s$^{-1}$, is an order of magnitude smaller than that found for the central star of NGC 6537, largely as a consequence of the smaller degree of extinction toward the former PN. 
For NGC 6537, the upper limit on  $L_{X,p}$ ruled out a close, magnetically active, main-sequence companion of type G or earlier, assuming the companion has been spun-up to coronal saturation levels ($\log{(L_{X,p}/L_{bol})} \sim -3$) via accretion of AGB ejecta  \citep[][and references therein]{Montez2015}. Following the same line of reasoning, the $L_{X,p}$ upper limit for NGC 2440 hence places even more stringent constraints on such a putative coronally saturated companion; we find such a companion must be of K or later spectral type (i.e., $L_{bol} \lesssim 3\times10^{32}$ erg s$^{-1}$). We stress that these X-ray-based limits on companion mass only apply to the specific case of a close, late-type companion whose internal structure is conducive to the generation of magnetic activity when spun up, as opposed to (for example) an A- or B-type main-sequence star, which would lack the requisite convective envelope.

\section{Analysis of JWST/NIRCam images}

\subsection{[Fe~{\sc ii}]/Br$\alpha$ ratio image}\label{sec:FeII_Bra_ratio}

\begin{figure}[h!]
    \includegraphics[width=\linewidth]{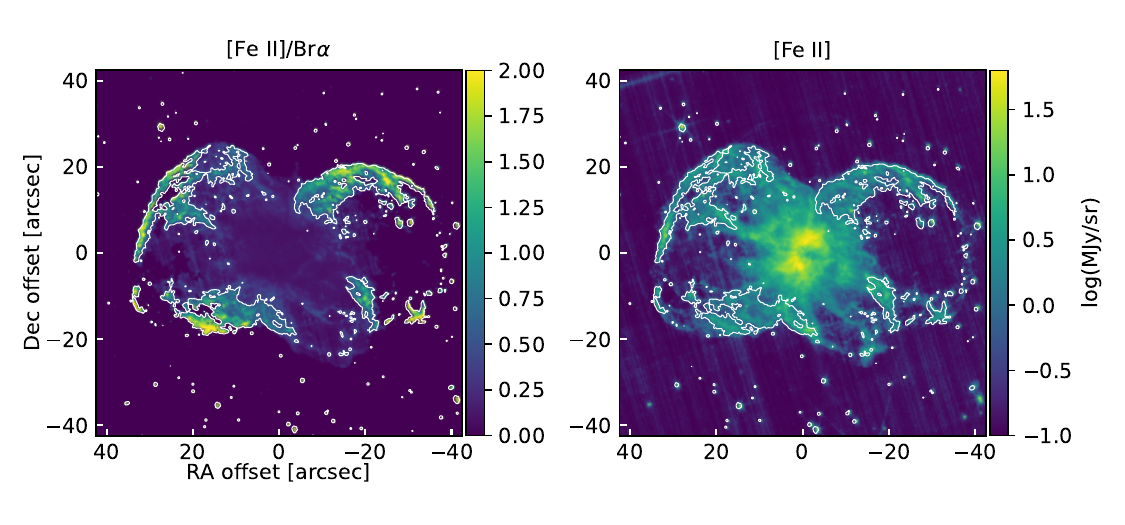}
    \caption{Left: [Fe~{\sc ii}]/Br$\alpha$ intensity ratio image, with F164N/F405N = 0.5 contour overlaid. Regions within this contour (i.e., with F164N/F405N $\ge$ 0.5) are likely to have [Fe~{\sc ii}]/Pa$\beta$ line ratios $\ge$ 0.25, indicative of shock-heated plasma, while the darkened regions (with F164N/F405N $\lesssim$ 0.1, implying [Fe~{\sc ii}]/Pa$\beta$ ratios $\lesssim$ 0.05) are likely dominated by photoionization \citep[][and references therein]{Koo2016}. Right: F164N image, with the same (F164N/F405N = 0.5) contour overlaid, for reference. Note the indications of shock heating along the outer limbs of the major lobes and along PA $\sim$70$^\circ$. }
    \label{fig:FeIIBra_ratio}
\end{figure}

In Fig.~\ref{fig:FeIIBra_ratio}, we present the ratio of F164N to F405N image surface brightnesses. As the images have been flux-calibrated (\S~2.1) and the relative bandpasses and efficiencies of the F164N and F405N filters\footnote{See {\tt https://jwst-docs.stsci.edu/jwst-near-infrared-camera/nircam-instrumentation/nircam-filters}} differ by $\stackrel{<}{\sim}$10\%, this ratio image should accurately represent the [Fe~{\sc ii}] 1.64 $\mu$m to Br$\alpha$ line intensity ratio to within $\sim$5\%, provided that continuum emission contributes negligibly to the flux in each narrow-band image. We note that this assumption is likely violated in the nebular core region within $\sim$5--10$''$ of the central star, where both ground-based off-line 2.14 $\mu$m imaging and ALMA 1.3 mm continuum imaging reveal bright emission \citep{Kastner1996,Moraga2026}; this continuum-bright core region is characterized by F164N/F405N ratios $\lesssim$0.1 in Fig.~\ref{fig:FeIIBra_ratio}. However, beyond this core region, the  F164N/F405N image should accurately represent the [Fe~{\sc ii}]/Br$\alpha$ intensity ratio. Such ratios of [Fe~{\sc ii}] to H recombination line strengths serve as potent diagnostics of the presence and strength of shocks. Specifically, both models and observations demonstrate that, in regions where [Fe~{\sc ii}]/Pa$\beta$ ratios $\gtrsim$0.1, shock excitation and ionization likely dominate over photoionization processes \citep[][and references therein]{Koo2016}. This regime of [Fe~{\sc ii}]/Pa$\beta$ ratio corresponds to [Fe~{\sc ii}]/Br$\alpha$ $\gtrsim$0.2 \citep[assuming Case B recombination;][]{HummerStorey1987}. 

In Fig.~\ref{fig:FeIIBra_ratio}, the shock/photoionization boundary is marked with a contour at F164N/F405N = 0.5 --- i.e., a factor $\sim$2.5 larger than the aforementioned threshold for shocks --- such that regions enclosed by this contour should be well within the shock excitation regime. Fig.~\ref{fig:FeIIBra_ratio} makes apparent that such shock-dominated regions are widespread throughout the limbs and outer reaches of NGC 2440's major lobe system. The regions where the [Fe~{\sc ii}]/Br$\alpha$ ratio (i.e., F164N/F405N ratio) exceeds 0.5, reaching values exceeding 2.0, form a four-fold (cloverleaf) pattern, with two main zones that are roughly aligned along PA $\sim$ 70$^\circ$, and a second pair forming a broken S-shaped structure that stretches across the southern and northern edges of the east and west major lobes, respectively. The latter structure appears analogous to the [Fe~{\sc ii}]-bright, S-shaped regions observed in the similarly high-excitation, molecule-rich bipolar PNe NGC 6302 and NGC 6537 \citep{Kastner2022,Kastner2025b}. In stark contrast, the zones along the minor lobes (i.e., along PA $\sim$35$^\circ$) and within the major lobe interiors (along PA $\sim$90$^\circ$) are generally characterized by [Fe~{\sc ii}]/Br$\alpha$ ratios $\lesssim 0.2$ --- i.e., much smaller than the predicted shock threshold --- and hence appear to be devoid of such strong, [Fe~{\sc ii}]-bright shocks.

\subsection{3.3 $\mu$m PAH emission map}\label{sec:PAHmap}

\begin{figure}[h!]
    \includegraphics[width=\linewidth]{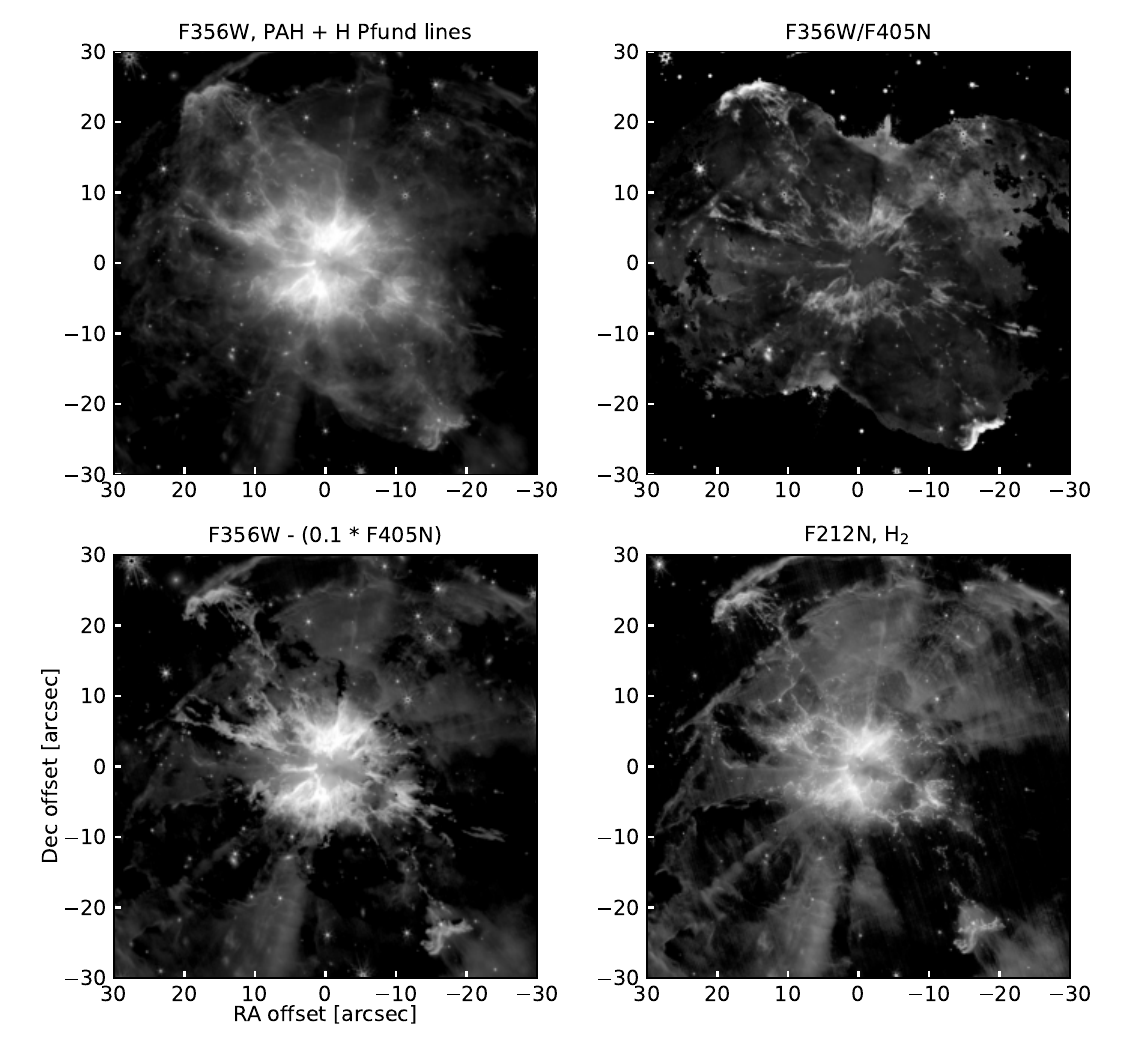}
    \caption{Steps in attempted isolation of PAH emission contribution to JWST/NIRCam F356W image of NGC 2440. Top left: pipeline-processed F356W image. Top right: F356W/F405N ratio image. Bottom left: corrected F356W image, obtained by subtracting 10\% of the flux in the F405N (Br$\alpha$) image to account for the likely contributions to the F356W flux from Pf$\gamma$ and Pf$\delta$ lines at 3.74 and 3.30 $\mu$m, respectively. Bottom right: F212N (H$_2$) image. Note the correspondence between the filamentary/knotty regions in this image and those in the corrected F356W image to its left.}
    \label{fig:PAHmap_4panel}
\end{figure}

\begin{figure}[h!]
\includegraphics[width=\linewidth]{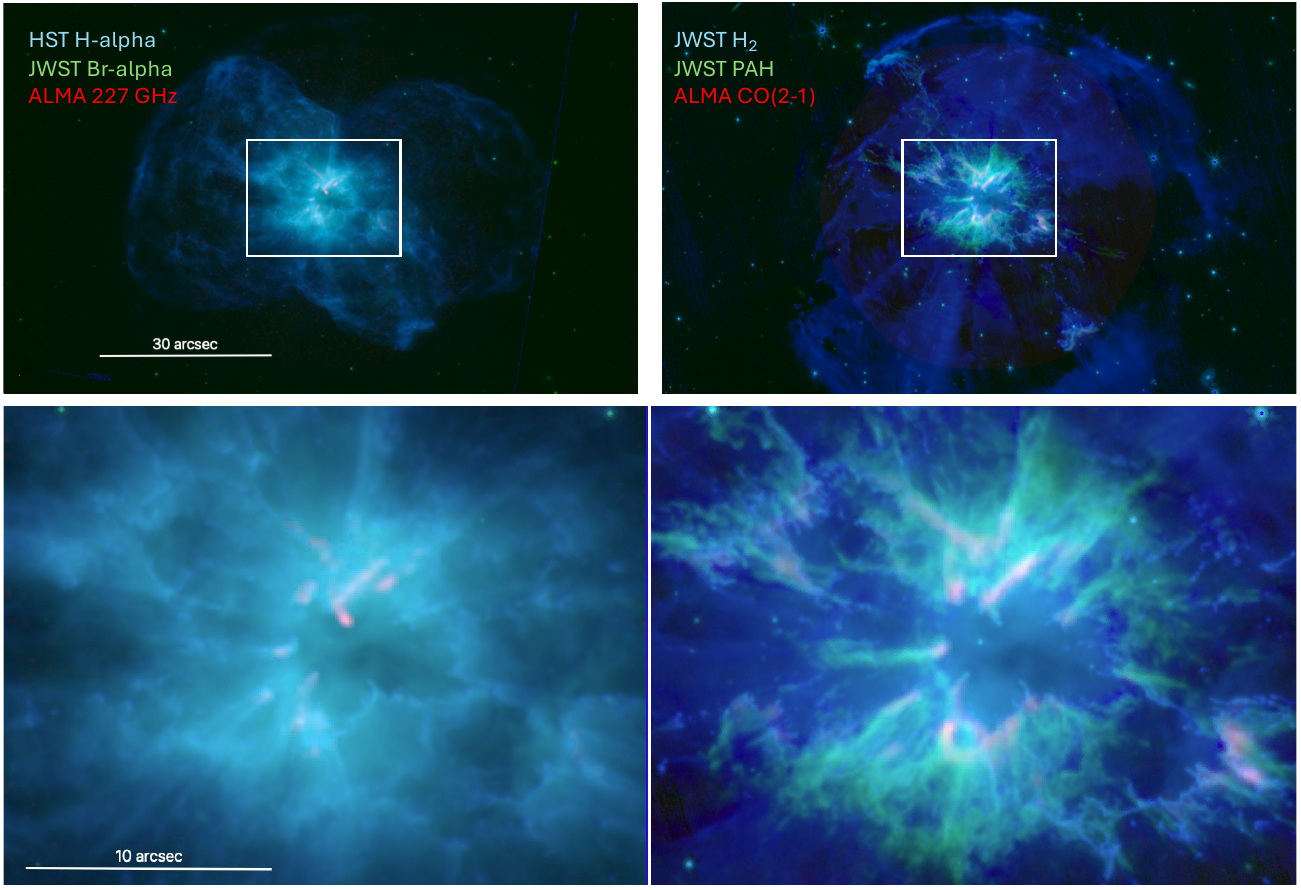}
    \caption{Multiwavelength views of emission from ionized gas (left panels) and molecular gas and dust (right panels) in NGC 2440. Left panels: Overlay of ALMA 227 GHz continuum emission map (red) on HST/WFPC2 H$\alpha$ (F656N; blue) and JWST/NIRCam Br$\alpha$ (F405N; green) images. 
    Right panels: ALMA ${12}$CO(2-1) emission map (red) overlaid on JWST/NIRCam H$_2$ (F212N) image (blue) and the 3.3 $\mu$m PAH emission image (green) obtained from the F356W image (\S~\ref{sec:PAHmap}). 
    The top panels display $\sim$$100''\times60''$ fields of view; the bottom panels display the same overlays for a $\sim$$30''\times20''$ region of the nebular core (white box in top panels).}
    \label{fig:CO_PAH_H2overlay}
\end{figure}

As noted in \S~\ref{sec:results}, in addition to spanning 3.3 $\mu$m PAH feature, the broad-band F356W image can include contributions from the Pf$\gamma$ and Pf$\delta$ lines at 3.74 and 3.30 $\mu$m, respectively. Given the high excitation conditions characteristic of NGC 2440's photoionized lobe regions, these line fluxes should be significant \citep[see, e.g., Fig.~2 in][]{Casassus2000}. The contributions from these two Pfund lines to the total F356W image surface brightness, $I({\rm Pf}\gamma+{\rm Pf}\delta)$, can be evaluated via the F356W to F405N image flux ratio, again assuming that the latter is dominated by Br$\alpha$ emission. Specifically, for Case B recombination, the ratio $I({\rm Pf}\gamma+{\rm Pf}\delta)/I({\rm Br}\alpha$ lies in the narrow range 0.22--0.23 over a wide range of plausible electron temperatures and densities \citep[i.e., 5,000--30,000 K and 10$^2$--10$^6$ cm$^{-3}$, respectively;][]{HummerStorey1987}. 

We present the F356W/F405N ratio image in Fig.~\ref{fig:PAHmap_4panel} (upper right), alongside the F356W image (upper left), for reference. Given the foregoing, we can identify nebular regions that are dominated by PAH emission as those zones in the F356W/F405N image with ratios exceeding $\sim$0.25. The most obvious such zones are the radial features seen just outside the core region that are primarily oriented along PA $\sim$160$^\circ$, and a nearly perpendicular pair of linear features lying well outside the core region along PA $\sim$70$^\circ$. The former features are likely associated with the torus at the core of NGC 2440, while the latter features appear to be well aligned with the exterior lobe regions along this same PA that are marked by [Fe~{\sc ii}]-bright shocks, in the F164N/F405N ratio image. The PAH emission is also evidently particularly enhanced in the knots at the tips of the minor lobes, where the F356W/F405N image ratios reach their peaks, with ratios $\gtrsim$1.0.

To attempt to generate an image of PAH emission from the F356W image, we corrected the F356W image for the expected contribution from the Pf$\gamma$ and Pf$\delta$ lines. As just noted, we expect F356W/F405N surface brightness ratios of $\sim$0.23 in regions dominated by Pf$\gamma$ and Pf$\delta$ emission; and, indeed, extensive regions of the major lobes display ratios near this value (Fig.~\ref{fig:PAHmap_4panel}, upper right). However, much of the minor lobe surface area displays smaller F356W/F405N ratios, in the range 0.10--0.15. Such small intensity ratios are incompatible with theoretical predictions of the $I({\rm Pf}\gamma+{\rm Pf}\delta)/I({\rm Br}\alpha$ ratio \citep{HummerStorey1987}, suggesting the minor lobes exhibit anomalously weak Pfund line emission relative to their Br$\alpha$ emission, by a factor $\sim$2. Regardless, to avoid overcorrecting for the potential Pfund line emission within the F356W bandpass, we constructed a PAH emission image by subtracting 10\% of the flux in the F405N image from the F356W image. 

The resulting corrected F356W image, which we expect to be dominated by 3.3 $\mu$m PAH emission, is displayed in the lower left panel of Fig.~\ref{fig:PAHmap_4panel}. As expected, this image is dominated by the aforementioned filamentary structures in the core (torus) region, the (perpendicular) radial features aligned along PA $\sim$70$^\circ$, and the knots at the tips of the polar lobes; weaker residual PAH emission is also seen throughout the PN halo region. Furthermore the emission along the rim of the east major lobe in the F356W image (Fig.~\ref{fig:PAHmap_4panel}, upper left) is weak or absent from the corrected F356W image (Fig.~\ref{fig:PAHmap_4panel}, lower left); evidently, this region is dominated by Pfund line (as opposed to PAH) emission. All of these structural features are also characteristic of the 2.12 $\mu$m H$_2$ emission from NGC 2440, as imaged through filter F212N (presented, for reference, in the lower right panel of Fig.~\ref{fig:PAHmap_4panel}), albeit with subtle but significant differences in relative surface brightness across the two images. Overall, the similarity of features in the lower two panels of Fig.~\ref{fig:PAHmap_4panel} supports the veracity of the empirical Pfund emission correction used to attempt to isolate the contribution of 3.3 $\mu$m PAH emission to the F356W image. While this Pfund-corrected image is hence hereafter referred to simply as ``the PAH image,'' we caution that we cannot exclude the possibility of significant contributions to the flux within the F356W bandpass from other emission lines and/or continuum emission. 

\subsection{Nebular core region}\label{sec:nebularCore}

Fig.~\ref{fig:CO_PAH_H2overlay} presents color overlays of our JWST/NIRCam images and archival HST/WFPC2 and ALMA images (see \S~\ref{sec:archivalData}) of NGC 2440, with the bottom panels showing zoomed-in views of the nebular core region. The left panels display the ALMA 227 GHz (1.3 mm) continuum image overlaid on HST/WFPC2 H$\alpha$ and JWST/NIRCam Br$\alpha$ images, while the right panels display the velocity-integrated ALMA 1.3 mm $^{12}$CO(2--1) emission map overlaid on the JWST/NIRCam PAH image (just described in \S~\ref{sec:PAHmap}) and the JWST/NIRCam H$_2$ image.  Under the assumption that the 1.3 mm continuum image is dominated by free-free emission from dense, ionized gas \citep[see][]{Moraga2026}, the two overlays in Fig.~\ref{fig:CO_PAH_H2overlay} hence reveal the detailed structures of ionized gas (left panels) and molecular gas and dust (right panels) within the core region. 

The overlay of ALMA CO and JWST/NIRCam PAH and H$_2$ images (Fig.~\ref{fig:CO_PAH_H2overlay}, lower right panel) demonstrates the clumpy/filamentary nature and physical stratification of the molecular gas and dust in the core region. Namely, the coldest ($\sim$50 K) molecular gas, traced by the mm-wave CO emission (red, in the right-hand panels), lies at the heads of dense clumps facing the central star; the hot, near-IR-emitting H$_2$ is more extended, forming what appear to be UV-irradiated and/or wind-blown tails emanating from the CO clumps and filaments; and the filamentary PAH emission overlaps with, but is more extended than, the H$_2$. Meanwhile, the composite HST+JWST+ALMA view of H recombination line and free-free emission from the nebular core (Fig.~\ref{fig:CO_PAH_H2overlay}, lower left panel) shows that the distribution of ionized gas closely traces (outlines) the same clumpy, filamentary structures seen in molecular gas and dust. The densest clumps, which appear bright in mm-wave continuum emission (hence red, in the lower left panel), display evidence for shadowing of the material behind from the central star's ionizing UV.

This stratified excitation/ionization structure is suggestive of the ongoing disruption and dispersal of NGC 2440's molecular torus by UV radiation and winds from its hot, luminous central star. Indeed, the structures in the bottom right panel of Fig.~\ref{fig:CO_PAH_H2overlay} appear very similar to, though perhaps less fragmented than, the heavily irradiated and wind-blown cometary globules that have been mapped in the same tracers --- i.e., mm-wave CO and near-IR H$_2$ and PAH emission --- in other molecule-rich PNe \citep[see, e.g.,][]{Huggins2002,Matsuura2009,DeMarco2022,Kastner2024,Wesson2024,Clark2025,Kastner2025a}.

\subsection{Minor lobe knot structure}\label{sec:knots}

\begin{figure}[h!]
    \includegraphics[width=.95\linewidth]{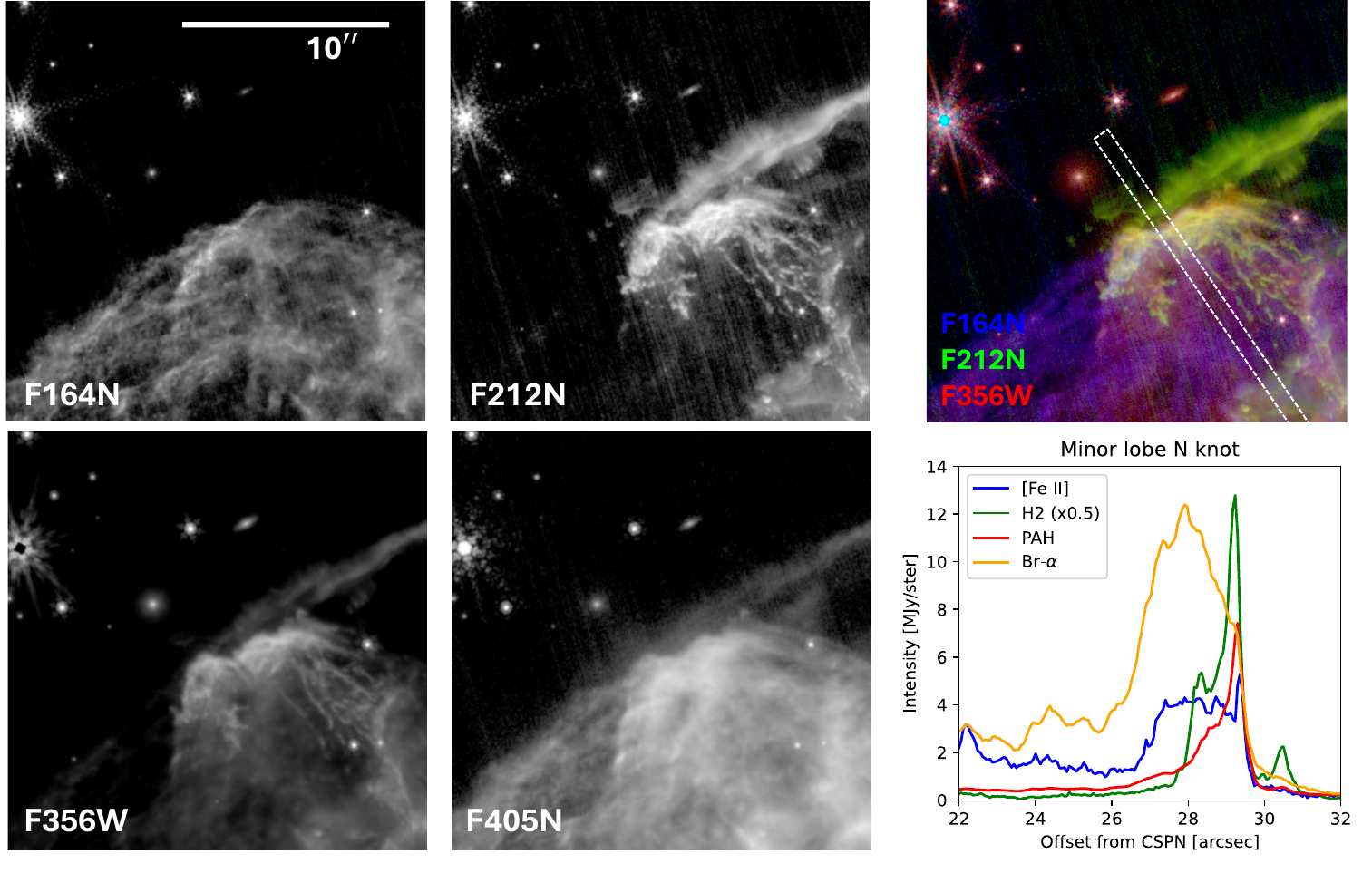}
    \vspace{-.1in}
    \vfill
    \includegraphics[width=.95\linewidth]{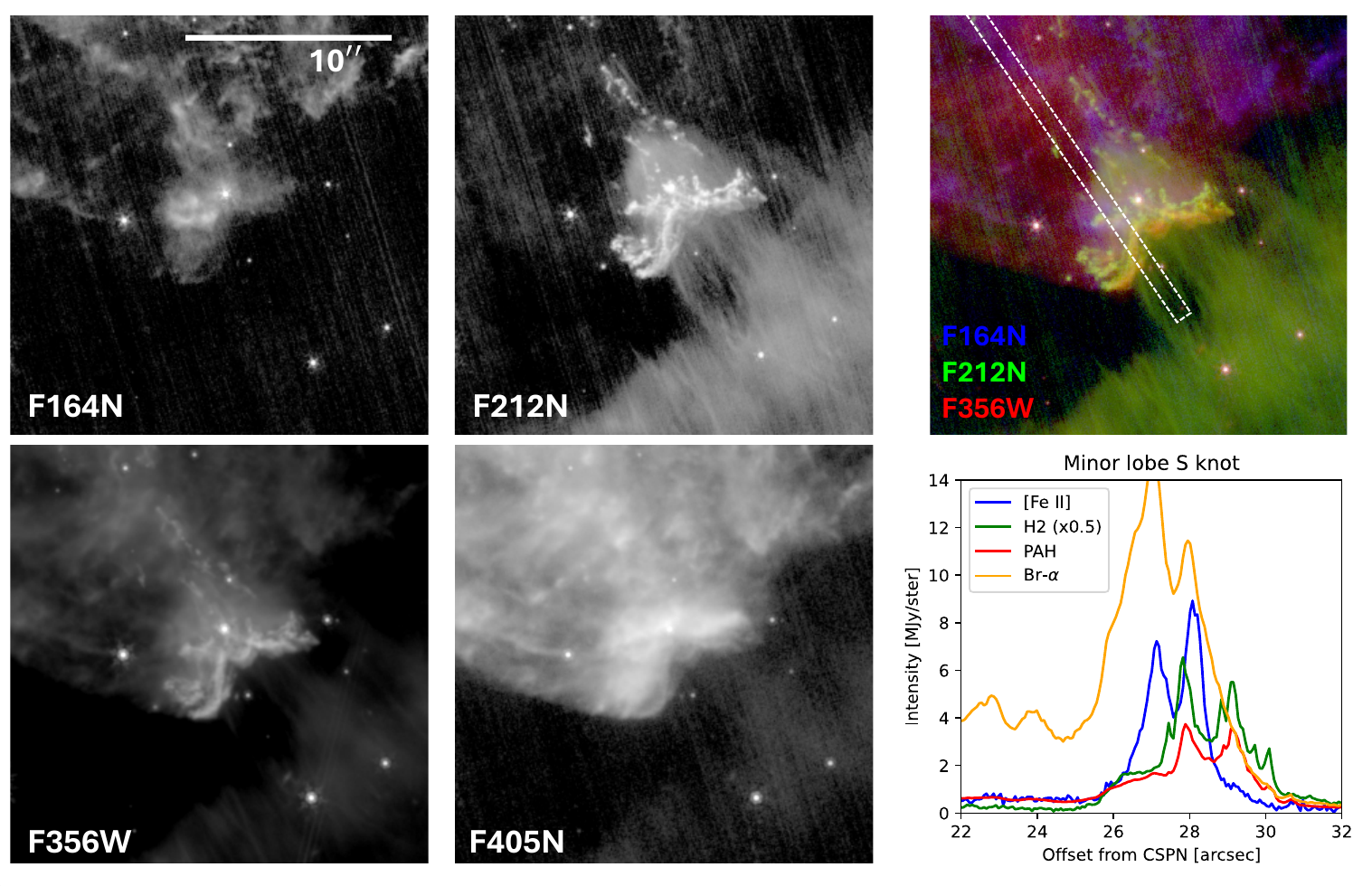}
    \caption{Structure of the knots at the tips of the minor lobes. Zoomed-in views of the knot regions are presented in the form of sets of six panels each, with the upper and lower panel sets illustrating the northeast- and southwest-directed knot structures, respectively. Greyscale representations of the four JWST/NIRCam images are shown in the left and middle columns of each set of six panels (with scale bars indicating surface brightnesses in MJy ster$^{-1}$). The upper right panel in each set displays a color overlay of the F164N, F212N, and F356W images (color coded B, G, R, respectively) overlaid with the 0.5$''$ width slit used to extract surface brightness profiles. The resulting profiles are displayed in the lower right panel of each set.
    }
    \label{fig:lobeKnotStruct}
\end{figure}

In Fig.~\ref{fig:lobeKnotStruct} we present zoomed-in views of the four JWST images centered on the knots at the tips of the minor lobes. These views make apparent that the northeast and southwest knots are best isolated in near-IR H$_2$ and PAH emission (filters F212N and F356W, respectively). Furthermore, the molecular gas and dust revealed by this near-IR emission is highly structured, consisting (in both knots) of bright, undulating front surfaces with trailing bright blobs and filaments. In contrast, the knots are seen to blend into their (lobe tip) surroundings in the [Fe~{\sc ii}] (F164N) and Br$\alpha$ (F405N) images. This widespread ionized gas, though also highly structured, forms parabolic structures that envelope the leading edges of the knots of molecular gas and dust. 

Fig.~\ref{fig:lobeKnotStruct} includes overlays of [Fe~{\sc ii}], H$_2$, PAH, and Br$\alpha$ intensity profiles, as extracted within 0.5$''$ strips oriented along the minor lobe symmetry axis, for each of the two knots. These intensity profiles reveal both the similarities of and differences between the northeast and southwest knot structures. In both knots, the peaks and general shapes of the H$_2$ and PAH emission profiles closely coincide, and the bulk of the [Fe~{\sc ii}] and Br$\alpha$ emission appears in the form of broad emission plateaus lying well behind the H$_2$ and PAH peaks. The two knots clearly differ in detail, however. In particular, whereas the northeast knot displays sharp leading edges in H$_2$, PAH, and [Fe~{\sc ii}] emission, the southwest knot displays sloped, bifurcated leading edges, with the two [Fe~{\sc ii}] peaks lying well behind the corresponding peaks in H$_2$ and PAH emission.

Overall, the zoomed-in views and intensity profiles in Fig.~\ref{fig:lobeKnotStruct} highlight the classical bow-shock architectures of the minor lobes. ALMA mm-wave CO imaging furthermore reveals that cold ($\sim$30--100 K) molecular gas comprises a significant component of the mass at the leading edges of both minor lobe knots \citep{Moraga2026}. We conclude that the minor lobes likely have been formed and shaped by shocks generated by the passage of compact molecular ``bullets'' that have been ejected by the central star system at velocities of $\sim$150 km s$^{-1}$ \citep[the lateral lobe tip expansion speeds found via the modeling of][]{Lago2016}. The undulating leading edges of the knots, as well as their complex blob/filament structures, furthermore indicate that the bullets are being fragmented and stripped by their interactions with the ambient medium.

Superficially at least, the bullet/sheath morphologies of the minor lobe knots at the tips of the NGC 2440 minor lobes revealed by the JWST images closely resemble those of the molecular bullets and Herbig-Haro (HH) objects that characterize the outflows from young stellar objects (YSOs). The massive YSO outflow sources DR 21 \citep{DavisSmith1996} and Orion K-L \citep{Bally2015} represent archetypes of such outflow knot systems. Indeed, the bullet/sheath bow-shock structures of the many individual high-velocity knots in the latter object \citep[see, in particular, Figs.\ 10 and 11 in][]{Bally2015} appear strikingly similar to the structures seen in Fig.~\ref{fig:lobeKnotStruct}. 

However, while these YSO and PN outflow structures are in many respects directly analogous, there are key differences. In particular, in the case of Orion K-L, the dense bullets and their enveloping, bow-shock sheaths are primarily detected in [Fe~{\sc ii}] and H$_2$, respectively. In the NGC 2440 minor lobe knots, the situation is reversed: i.e., the bullets are brighter and (hence) best detected in H$_2$ (and PAH) emission, and the resulting bow shocks are brighter in [Fe~{\sc ii}] (and Br$\alpha$) emission. 
These inverted structures are a natural consequence of the fact that, in YSO outflows, the dense bullets are interacting with cold, ambient molecular cloud material, such that the (shock-ionized) leading edges of the bullets emit in [Fe~{\sc ii}], while the swept-up molecular cloud material in the surrounding, parabolic shock fronts emits strongly in H$_2$ \citep{Bally2015}. In contrast, the bullets at NGC 2440's minor lobe tips are composed of cold molecular gas and dust that has been shock-heated, as evidenced by bright H$_2$ and PAH emission, and these bullets are interacting with an ambient medium consisting of previously ejected AGB envelope material that has been flash-ionized by the hot, luminous CSPN and subsequently shock-excited by the impact of the bullets. The photoionized gas thus emits brightly in Br$\alpha$, while the shock excitation of this photoionized bow-shock sheath material is revealed by the bright [Fe~{\sc ii}] emission that envelopes and trails the knots.

\subsection{NGC 2440's central star: constraints on proper motion and IR excess}\label{sec:CSPN}

\subsubsection{Halo-star displacement and CSPN proper motion}

In their study of PN ``haloes'' for signs of interactions between PN and ISM, \citet{RamosLarios2009} feature NGC 2440 as a likely example of the presence and distortion of such a PN-ISM interaction zone due to the proper motion of the PN progenitor star. Specifically, the lopsided ``shell'' emission detected in the Spitzer/IRAC mid-IR imaging presented in \citet{RamosLarios2009} --- and now imaged in unprecedented detail by JWST/NIRCam (see \S~\ref{sec:halo}) --- is attributed by those authors to ram pressure stripping of AGB ejecta that preceded PN formation. Indeed, the structure of the NGC 2440 halo, as revealed by the JWST/NIRCam H$_2$ image, closely resembles the structures of the extended dusty envelopes of AGB stars that are undergoing ISM interactions \citep{Cox2012}. The similarity of the H$_2$ halo to the so-called ``fermata'' morphology class of AGB-ISM interaction structures identified by \citet{Cox2012} is especially striking. Those authors note that such structures most closely resemble theoretical predictions of wind bow shock surfaces.

\begin{figure}
    \includegraphics[width=\linewidth]{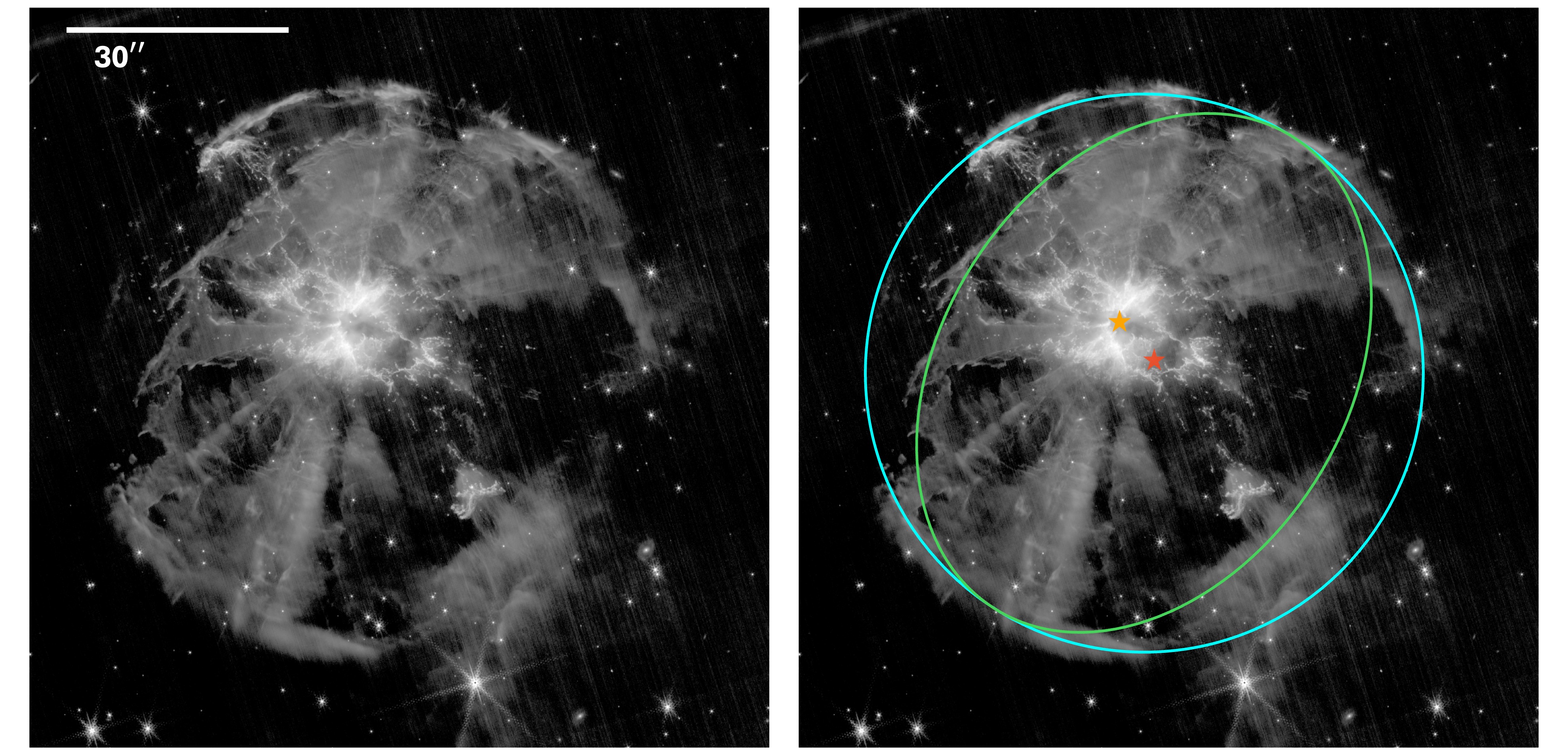}
    \caption{JWST/NIRCam F212N image of NGC 2440 (greyscale intensities in MJy ster$^{-1}$). The radius of the cyan circle in the right-hand panel is 38$''$. The green ellipse, discussed in \S~\ref{sec:halo}, has semimajor and semiminor axes of 38$''$ and 28$''$, respectively, with minor axis oriented along PA 60$^\circ$. The centers of both circle and ellipse, indicated by the red star, lie at (J2000 RA, dec) 7:41:55.02, $-$18:12:37.8, an offset of 8.1$''$ (along PA 214$^\circ$) from the PN's central star, whose position, indicated by the orange star, is (J2000 RA, dec) 7:41:55.34, $-$18:12:31.12.}
    \label{fig:F212N_2ellipses}
\end{figure}

The geometric center of the circular, $\sim$40$''$ radius halo that is prominent in the NIRCam 2.12 $\mu$m and PAH images (Fig.~\ref{fig:Bruce_4panel}) is clearly well displaced from the position of the central star. Specifically, we find a displacement of 8.1$''$ along PA 214$^\circ$  (Fig.~\ref{fig:F212N_2ellipses}).If the halo constitutes quasi-spherical AGB star ejecta, and the CSPN's 8.1$''$ displacement from the geometric center is due to the star's space motion through the ISM \citep{RamosLarios2009}, then an estimate of the halo's dynamical age should place constraints on the proper motion of the central star. A circle placed along the apparent edge of the H$_2$-emitting halo has a radius of $\sim 39"$, with an estimated uncertainty of $\sim$5\% (Fig.~\ref{fig:F212N_2ellipses}). 
For an assumed distance to NGC 2440 of 1.6 kpc (see Introduction), the projected halo radius is $\sim$0.30 pc ($9.1\times10^{17}$ cm). Assuming a typical AGB envelope expansion velocity of $15\pm5$ km s$^{-1}$, we obtain an estimated halo dynamical age of $(1.9\pm0.6) \times10^4$ yr. Adopting this estimate as the time taken for the star to migrate from the geometric center of the H$_2$ bubble to present position yields a predicted CSPN proper motion of $0.39\pm0.13$ mas yr$^{-1}$, with components of $\mu_{RA}  = 0.18 \pm 0.06$ mas yr$^{-1}$ and $ \mu_{DEC} = 0.35 \pm 0.12$ mas $^{-1}$.

In comparing the position of the CSPN in the HST/WFPC2 and JWST/NIRCam images --- which were obtained in 2007 February and 2024 October, respectively --- the proper motion of the CSPN is undetectable. Specifically, we find the CSPN position to be (RA, dec) = (7:41:55.338, $-$18:12:31.05) in both the WFPC2 F555W and NIRCam F164N images, with estimated uncertainties (centroid errors) of 0.01$''$ in both RA and dec in both images. The positions of Gaia sources in the near-field of the CSPN, including the CSPN itself, verify that the CSPN's position had not changed by more than these estimated centroiding errors in the 17.7 years between HST and JWST observations. This positional uncertainty and time baseline translate to an upper limit on the CSPN's proper motion of $<$0.56 mas yr$^{-1}$, which is not quite sufficient to test the preceding CSPN proper motion prediction. 

We are thus unable, on the basis of this comparison of JWST and HST images, to either refute or confirm the hypothesis that the displacement of the CSPN from the halo's geometric center is due to the space motion of the progenitor through the Galactic ISM; nor does this proper motion analysis clarify whether the halo's various distortions and asymmetric features --- e.g., the H$_2$-emitting cloud located well to the halo's southwest --- are the result of PN-ISM interactions. Given that position measurements of the central star of NGC 2440 was included in Gaia Data Releases 2 and 3, it is possible that future Gaia data releases might include proper motion measurements at precision sufficient to test the PN-ISM interaction model for NGC 2440's star-halo offset and its outer halo structures.

\subsubsection{CSPN spectral energy distribution}

\begin{figure}[h!]
    \includegraphics[width=0.75\linewidth]{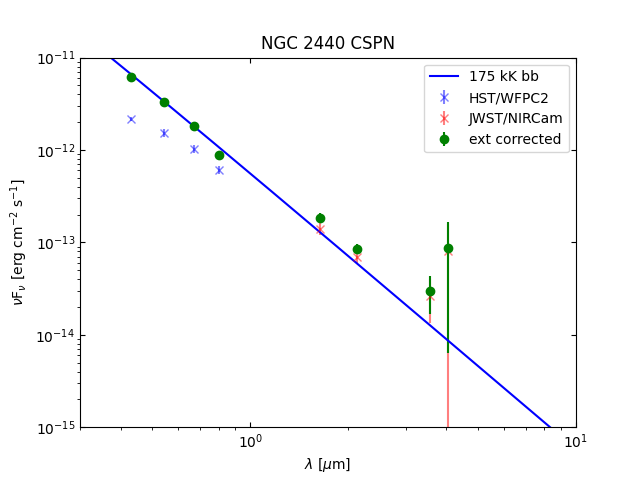}
    \caption{The SED of NGC 2440's central star, as obtained from photometry of JWST/NIRCam and archival HST/WFPC2 images. Crosses and filled circles represent observed and extinction-corrected fluxes, respectively. The photometry is overlaid with a 175kK blackbody normalized to the extinction-corrected HST/WFPC2 F555W flux. See text (\S~\ref{sec:CSPN}).}
    \label{fig:SED}
\end{figure}

In Fig.~\ref{fig:SED}, we display the spectral energy distribution (SED) of the central star of NGC 2440 as extracted from the JWST/NIRCam images in combination with archival HST/WFPC2 images, the latter through filters roughly corresponding to the $BVRI$ passbands (i.e., filters F439W, F555W, F657W, and F814W). The uncertainties in the measured fluxes, which are dominated by uncertainties in determination of the nebular background, are typically $\sim$10--20\% apart from the JWST/NIRCam F356W and F405N flux measurements, which have uncertainties in excess of $\sim$50\%. The measured F555W flux is roughly equivalent to a $V$ magnitude of 17.8, in reasonable agreement with (pre-COSTAR) HST/WFC photometry of the NGC 2440 central star presented by \cite{Wolff2000}, who found $V=17.64$. Fig.~\ref{fig:SED} also displays fluxes after correction for extinction, assuming $E(B-V)=0.27$ \citep{Miller2019}.

The model overlaid on the CSPN SED in Fig.~\ref{fig:SED} consists of a 175 kK blackbody normalized to the extinction-corrected HST/WFPC2 F555W flux. The adopted temperature is based on the results of CSPN modeling presented in \cite{Miller2019}. Such a hot blackbody evidently well matches the slope of the extinction-corrected  HST/WFPC2 fluxes \citep[although the slope in the visible regime is relatively insensitive to the adopted temperature for models $>$100 kK;][]{Wolff2000}. The model bolometric luminosity (adopting $D=1.6$ kpc) is $\sim$1700 $L_\odot$, within the (considerable) range of literature luminosities reported in \citep[][and references therein]{Miller2019}.

The CSPN SED displays marginal evidence for a modest near-IR excess, relative to the CSPN photosphere (hot blackbody) model, in Fig.~\ref{fig:SED}. As discussed in \citet{Kastner2025b}, such CSPN IR excesses are frequently detected in JWST imaging of PNe --- particularly those associated with molecule-rich nebulae (like NGC 2440) --- and are indicative of dusty circumstellar (possibly circumbinary) disks orbiting the central stars. However, given the large uncertainties in the JWST image photometry resulting from the significant nebular background (which is particularly bright in the F356W and F405N images), the present data are inconclusive as to the presence and degree of IR excess at the CSPN of NGC 2440. Confirmation will require followup mid-IR imaging with JWST, using its MIRI camera. 

\section{Discussion: NGC 2440's complex, nested core/lobe/halo system} \label{sec:Discussion}

\begin{figure}[h!]
    \centering
    \includegraphics[width=0.9\linewidth]{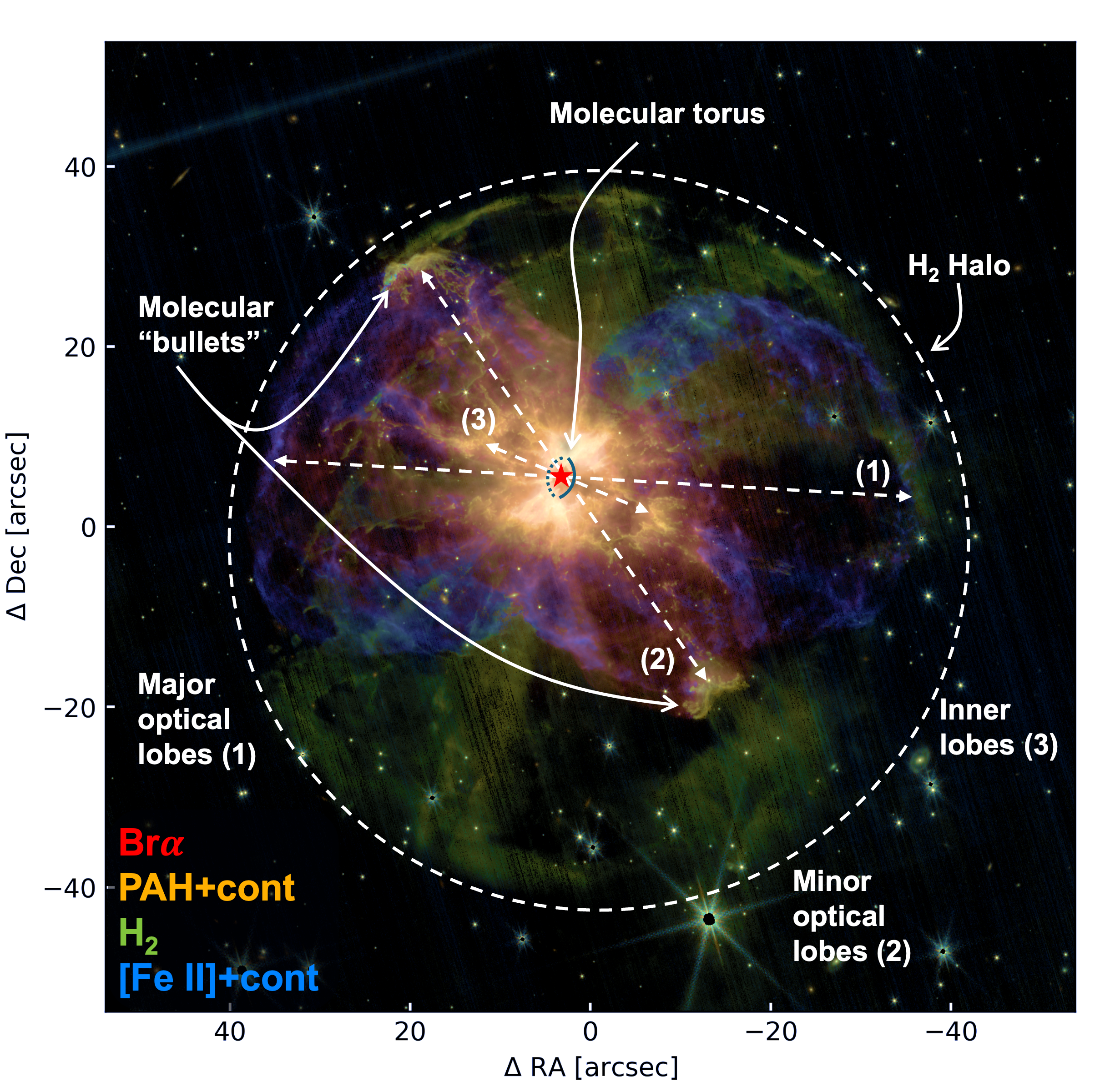}
    \caption{Overlay of JWST/NIRCam Br$\alpha$ (4.05 $\mu$m, red), PAH+continuum (3.57 $\mu$m, yellow), H$_2$ (2.12 $\mu$m, green), and [Fe~{\sc ii}] (1.64 $\mu$m, blue) images of NGC 2440, with annotations describing the various structural elements discussed in \S~\ref{sec:Discussion}. The dashed circle outlines the H$_2$+PAH halo of NGC 2440. The three pairs of lobes described in the text are denoted by three sets of arrows: (1) major optical lobes; (2) minor optical lobes; (3) inner (core) molecular lobes. The fragmented molecular torus is designated by the small, dark blue ellipse surrounding the central star (position marked by the red star).}
    \label{fig:diagram}
\end{figure}

In Fig.~\ref{fig:diagram} we present an annotated color overlay of the four JWST/NIRCam images of NGC 2440 that highlights the PN's main structural features, whose appearances (or lack thereof) in the individual images, as well as HST/WFPC2 and ALMA imaging, are summarized in Sec.~\ref{sec:results}. Here, we point out inferences that can be drawn concerning the natures and origins of each of these main nebular structures, placing the foregoing analysis of the JWST/NIRCam imaging in the context of previous studies of NGC 2440. 

\subsection{Major optical lobes}\label{sec:majorlobes}

The major (wide, bulbous) optical lobes emit brightly in both Br$\alpha$ and [Fe {\sc ii}], and are conspicuously absent from both the H$_2$ image and PAH map (Fig.~\ref{fig:fullFOV} and lower right panel of Fig.~\ref{fig:PAHmap_4panel}). The lobes appear nearly spherical in both Br$\alpha$ and [Fe {\sc ii}], and --- at least as seen in projection --- both appear to terminate at or very near the outer edge of the circular halo traced by PAH and H$_2$ emission, with the east lobe somewhat flattened at its (terminal) lobe-halo intersection (see two bottom panels of Fig.~\ref{fig:fullFOV} and two bottom color overlays in Fig.~\ref{fig:Bruce_4panel}). These regions are notable for their large [Fe {\sc ii}]/Br$\alpha$ ratios, indicative of shock excitation (see \S~\ref{sec:FeII_Bra_ratio} and Fig.~\ref{fig:FeIIBra_ratio}). As noted, the circular halo H$_2$ and PAH emission appears to have gaps or holes along its eastern and (to a lesser extent) western edges that closely correspond to the tips of the major lobes. 

Taken together, the foregoing suggests that the lobes, which have deprojected terminal velocities of $\sim$160 km~s$^{-1}$ and transverse expansion speeds of $\sim$50--60 km~s$^{-1}$ \citep[][]{Lopez1998,Lago2016}, are expanding (inflating) as a result of the thermal pressure of interior shocked, fast winds that were launched along PA $\sim$85$^\circ$ and inclination $\sim$27$^\circ$ \citep[based on the SHAPE model presented in][]{Lago2016}. We further infer that the shock-driven [Fe {\sc ii}] emission most likely traces the working surfaces where these fast, collimated winds interact with the previously ejected, slow-moving ($\sim$10 km~s$^{-1}$) AGB envelope mass that forms the PN's spherical halo (see below). The presence of gaps in the circular halo in H$_2$ and PAH emission at these interaction regions suggests that the energetic interactions generating [Fe {\sc ii}] have dissociated the molecular gas and destroyed (small) dust grains along these working surfaces. Adopting the SHAPE model parameters \citep{Lago2016} and assuming constant outflow velocity, the collimated outflows that generated the major lobes would have dynamical ages of $\sim$1600 yr \citep[here adapting the major lobe dynamical age estimate of][for our adopted distance to NGC 2440 of $D=1.6$ kpc]{Moraga2026}. However, given the likelihood that the aforementioned lobe-halo interactions have significantly decelerated the outflows along PA $\sim$85$^\circ$, this represents a lower limit on the time since the onset of the outflows that generated the major lobes. 

\subsection{Minor optical lobes}\label{sec:minorlobes}

The minor (narrow) optical lobes are somewhat more conspicuous in Br$\alpha$ than [Fe~{\sc ii}]. 
The bright H$_2$ emission from the knots at the lobe tips \citep[designated KN and KS for the northern and southern knots, respectively, by][]{Lopez1998} are the only clear signatures of the minor lobes in the H$_2$ image. These knots are also bright in PAH emission (Fig.~\ref{fig:fullFOV}) and in [N~{\sc ii}] \citep{Lopez1998}, and are strong sources of mm-wave CO, HCO$^+$, HCN, and CN emission \citep{Moraga2026}. 

Given the prominence of the lobe-capping knots in all of these tracers, we interpret the structure of the minor lobes as tracing bow shocks generated by fast-moving ($\sim$150--180 km~s$^{-1}$), dense molecular ``bullets'' that were ejected along PA $\sim$35$^\circ$ and inclination $\sim$-5$^\circ$, where these speeds and directions are again based on the SHAPE model presented in \citet{Lago2016}. The detailed structures of the resulting bullet/bow-shock regions, discussed in Sec~\ref{sec:knots}, are well illustrated in Fig.~\ref{fig:lobeKnotStruct}. Models of fast-clump-generated bipolar lobes \citep[e.g.,][]{Balick2017} support such an interpretation. This lobe formation and sculpting mechanism would appear to contrast sharply with that of the major lobes, as just described; i.e., the wide major lobes show no evidence of dense molecular bullets (knots) at their tips. However, the transverse expansion speeds of the minor (narrow) lobes are also quite large \citep[$\sim$40 km~s$^{-1}$;][]{Lago2016}. This implies that their structural evolution, like that of the major lobes, appears to be governed by internal thermal pressure at present. Hence, it seems that the minor lobes are now making the transition from cavities excavated by fast-moving molecular bullets to fully thermalized cavities, as the inner shock generated by the passing bullets propagates back towards the nebular center \citep[see, e.g., models presented in][]{HuarteEspinosa2012}. 

Given the similarity of the size scales and outflow velocities of the narrow (minor) lobes to those of the major (wide) lobes, one might infer that the molecular bullets that have sculpted the minor lobes must have been launched at roughly the same epoch as the major lobe outflows, i.e., $\sim$1600 yr in the past (for our adopted distance of 1.6 kpc). However, as noted in \S~\ref{sec:majorlobes}, the expansion of the major lobes has likely been slowed by their interaction with the PN's quasi-spherical halo, suggesting that the minor lobes are in fact younger than the major lobes.

\subsection{Inner torus/lobe system}\label{sec:innerlobes}

While the core region of NGC 2440 (within $\sim$10$''$ of the central star) displays the brightest emission in all four JWST/NIRCam filters, its filamentary features and torus/lobe structure are most pronounced in the H$_2$ and PAH images (Figs.~\ref{fig:Bruce_4panel} and ~\ref{fig:PAHmap_4panel}, bottom frames). As discussed in \S~\ref{sec:PAHmap} and illustrated in Fig.~\ref{fig:CO_PAH_H2overlay} (lower right panel), there is a particularly strong correlation between the H$_2$, PAH, and mm-wave CO emission, as expected if the near-IR H$_2$ and PAH emission traces the hot ($\sim$1000--3000 K) shocked, ablating, and/or UV-irradiated and surfaces of dense, cold ($\sim$30--100 K) molecular clumps and filaments detected in CO and other molecular lines in the mm-wave regime \citep[][]{Moraga2026}. 

The estimated dynamical age of the molecular gas structures at the nebular core is $\sim$2400 yr \citep[where we have rescaled the age estimated by][to be consistent with our revised distance estimate of 1.6 kpc]{Moraga2026}. The dynamical age estimate by \citet{Moraga2026} was based on a simple model of an expanding circular torus oriented along PA $\sim$150--160$^\circ$, i.e., perpendicular to the apparent inner outflow axis identified by \citet[][]{Lopez1998}. Although \citet[][]{Lopez1998} speculated that this inner outflow structure might be a new bipolar flow within NGC 2440, \citet[]{Moraga2026} concluded that the ejection of the core molecular torus/lobe structure within NGC 2440 likely predates the ejection of its lobe pairs, given their $\sim$1600 yr dynamical ages (again rescaled, in keeping with our revised distance estimate). We note here that both the apparent ongoing fragmentation of the torus and the punctures in the associated molecular lobe structures (see Fig.~\ref{fig:CO_PAH_H2overlay}, right panels) further support a model wherein the molecular outflow structures within $\sim$10$''$ of the central star in fact predate the collimated outflows that have generated its more extended polar lobes.

\subsection{Circular halo and associated structures} 
\label{sec:halo}

The H$_2$- and PAH-bright halo encircling the major and minor lobes of NGC 2440 is perhaps the most unusual and striking aspect of this complex nebula. The halo, which is mentioned in early studies of the PN \citep[e.g.][]{KalerAller1974}, was faintly apparent in early H$_2$ imaging \citep{Latter1995,Kastner1996} and archival HST/WFCP2 imaging (e.g., Fig.~\ref{fig:HSTvsJWST}), and was previously best detected and defined in Spitzer/IRAC (broad-band) mid-IR imaging \citep{RamosLarios2009}. However, our JWST/NIRCam images --- and, in particular, the color overlays in Fig.~\ref{fig:Bruce_4panel} --- now reveal its rich structure in detail. 

As noted in \S~\ref{sec:CSPN}, the halo is seen to be nearly circular in the JWST/NIRCam PAH and H$_2$ images; the halo has a sharp, well-defined perimeter of radius $\sim$39$''$, apart from a zone of diffuse emission between PAs of $\sim$200--240$^\circ$  (Fig.~\ref{fig:F212N_2ellipses}). We also detect faint, diffuse H$_2$ emission at the extreme southwest corner of the F212N image (beyond the image frame included in Fig.\ref{fig:fullFOV}), $\sim$85$''$ to the west-southwest of the central star, corresponding to diffuse mid-IR emission previously faintly detected in Spitzer/IRAC imaging \citep{RamosLarios2009}. As previously noted, the perimeter of the halo shows gaps in H$_2$ emission (in the F212N image) that are spatially coincident with the outer limbs of the major lobes, while in the F356W image, the halo is nearly continuous around its full circumference. 
The numerous radial features within the spherical halo that were faintly apparent in the Spitzer/IRAC, H$_2$, and HST/WFPC2 imaging are very well defined in the JWST/NIRCam H$_2$ image. The brightest and most conspicuous of these lie along PAs of roughly $-$10$^\circ$ and 165--170$^\circ$, in apparent opposition, with fainter radial features detected along PAs $\sim$135$^\circ$ and $\sim$290--320$^\circ$. There are also hints of concentric arcs seen cutting across the brighter radial features; these arcs appear especially pronounced within the radial features oriented along the PA range 165--170$^\circ$. 

Various models might explain the presence of the circular halo around NGC 2440 and its associated system of radial features. One possibility is that the halo was formed via the ejection of AGB envelope material during one or more very late AGB thermal pulses of the progenitor AGB star. Such a mechanism has been proposed to explain the presence of detached, circular halos around other PNe \citep[see, e.g., ][and references therein]{StanghelliniPasquali1995,Guerrero2020}. Alternatively, as discussed in \S~\ref{sec:CSPN} and \citet{RamosLarios2009}, the off-center halo could result from interactions between the stellar ejecta forming the PN and the ISM that are further enhanced by the proper motion of the PN progenitor during its heavily mass-losing AGB stages. These two mechanisms are in fact not mutually exclusive, as impulsive mass loss resulting from late AGB thermal pulses would enhance the densities of the regions of interaction between AGB envelope and ISM. In either case the halo's radial features, now clearly seen in the JWST/NIRCam images, likely trace the irradiation of neutral halo material by central star UV, with the bright spoke-like features indicative of directions in which this neutral halo mass is directly exposed (i.e., has direct lines of sight) to the central star's photosphere.

Upon closer inspection of the NIRCam 2.12 $\mu$m H$_2$ image, it is also apparent that a large, arc-like structure with sawtooth-like edge cuts across the eastern hemisphere of the circular halo (Fig.~\ref{fig:F212N_2ellipses}). An apposing arc-like feature also appears to thread through the western hemisphere, opposite the sawtooth-edged arc to the east. Together, these arc features appear to trace an ellipse with semimajor and semiminor axes of 38$''$ and 28$''$, respectively, with its minor axis oriented along PA 60$^\circ$ (Fig.~\ref{fig:F212N_2ellipses}, right panel). The previously noted system of concentric arcs appears to extend this overall elliptical structure into the interior; furthermore, this larger ellipse orientation (PA $\sim60^\circ$) is very similar to that of the molecular torus at the nebular core \citep{Moraga2026}. We hence speculate that the outermost elliptical H$_2$ emission structure marks the tilted equatorial plane of the system and, more specifically, the interaction of the PN progenitor system's equatorially directed mass loss with its spherical halo. The minor/major axis ratio of the elliptical structure implies that the equatorial plane has an inclination of $\sim$54$^\circ$ out of the sky plane. While this inferred inclination is significantly larger than that inferred for the PN's major lobe system \citep[i.e., $\sim$27$^\circ$;][]{Lago2016}, such a misalignment of equatorial plane and major lobes would be very similar to that between the inclinations of the PN's major and minor lobe systems \citep[27$^\circ$ vs.\ $-$5$^\circ$;][]{Lago2016}.

\section{Summary and Conclusions}

We have presented a JWST/NIRCam imaging study of near-IR Br$\alpha$, [Fe~{sc ii}], H$_2$, and PAH emission from the much-scrutinized multipolar planetary nebula (PN) NGC 2440, as obtained via NIRCam imaging through filters F164N, F212N, F356W, and F405N (respectively). The images reveal, in vivid detail, the main structural components of NGC 2440. Moving outward from the central star, which is detected in all four NIRCam images, these components consist of: 
\begin{itemize}
    \item A molecule- and dust-rich core region, featuring a fragmented equatorial torus and orthogonal lobes, oriented along PA $\sim$60$^\circ$, which are traced by H$_2$ and PAH emission (\S~\ref{sec:innerlobes});
    \item Two main (wide/major and narrow/minor) lobe pairs: a major lobe pair (\S~\ref{sec:majorlobes}), oriented along PA $\sim$85$^\circ$, which is outlined by energetic, [Fe~{\sc ii}]-bright shocks, and a minor lobe pair (\S~\ref{sec:minorlobes}), oriented along PA $\sim$35$^\circ$, which has evidently been carved by fast-moving, molecule- and dust-rich bullets (knots) at the lobe tips (\S~\ref{sec:knots});
    \item A surrounding, nearly spherical, H$_2$- and PAH-emitting halo, with superimposed, large-scale, equatorially directed outflow (\S~\ref{sec:halo}). 
\end{itemize}  

The regions of the major lobes of NGC 2440 that are undergoing energetic shocks are revealed via the spatial distribution of the ratio of [Fe~{\sc ii}]/Br$\alpha$ (F164N/F405N) emission (\S~\ref{sec:FeII_Bra_ratio}). We find that the [Fe~{\sc ii}]/Br$\alpha$ ratio increases steeply at interfaces between the major lobes and surrounding halo, indicating that these interfaces mark the working surfaces where fast, directed bipolar outflows slam into previously ejected gas and dust. Evidently, however, the shock velocities and/or plasma densities at these [Fe~{\sc ii}]-bright lobe-halo interfaces, as well as at the tips of the bullet-carved minor lobes, are insufficient to generate significant X-ray emission, given the nondetection of such emission in our $\sim$70 ks Chandra/HRC-I exposure (\S~\ref{sec:ChandraResults}).

We attempt to elucidate the zones of UV-irradiated dust and gas within NGC 2440 via correction of the broad-band 3.56 $\mu$m (F356W) image for the contributions of Pfund H line emission (\S~\ref{sec:PAHmap}).  The resulting inferred surface brightness distribution of PAH emission closely corresponds to that of H$_2$ emission as imaged through F212N, as well as CO emission as imaged by ALMA, with a stratified structure indicative of heavily irradiated and/or wind-ablated molecular gas and dust in the fragmented torus structure and the associated, molecule-rich inner lobe system.

In deconstructing and disentangling the anatomy of NGC 2440 into distinct structural components, 
the JWST/NIRCam imaging results, in combination with those from the new Chandra/HRC and archival HST/WFPC2 and ALMA imaging, shed new light on NGC 2440's 
ongoing structural and physical evolution. We propose the following sequence of events that likely describe this evolution.
\begin{itemize}
    \item The spherical H$_2$-emitting and PAH-emitting halo surrounding NGC 2440 was produced by quasi-spherical mass loss by its AGB progenitor, which was subsequently reshaped by ejecta-ISM interactions over timescales of a few $\times$$10^4$ yr. Such a model, first proposed by \citet{RamosLarios2009}, is strongly supported by the NIRCam imaging, in the form of the halo's sharp, circular boundary in H$_2$ and PAH emission; its trailing, faint H$_2$-emitting tail; and the off-center position of the central star with respect to the halo center (although we cannot obtain useful constraints on the central star's proper motion from measurements of its position in the new JWST/NIRCam vs.\ prior-epoch HST/WFPC2 images; \S~\ref{sec:CSPN}).
    \item During or following the ejection of the material that now forms the quasi-spherical PN halo, the AGB ejecta appears to have been focused along the equatorial plane, most likely as a result of the gravitational influence of a close binary companion \citep[e.g.,][]{MastrodemosMorris1999}. 
    Evidence of such pre-PN mass loss focusing is ``etched'' on the H$_2$ halo, in the form of a large, superimposed elliptical structure that may be the projected region of equatorial overdensity within the halo material (Fig.~\ref{fig:F212N_2ellipses}), as well as partial arc structures. The latter structures likely represent fragments of a larger, binary-induced spiral structure \citep[see, e.g.,][and refs therein]{DeMarco2022}.
    \item The molecular torus and molecule-rich inner lobe system were evidently the next axisymmetric structures to be ejected by the central star (or stars), followed by the formation of the major and minor lobe systems via faster, more tightly collimated outflows. This ejection sequence is based on the inference that the estimated dynamical age of the molecular torus exceeds that of the lobes \citep[i.e., ages of $\sim$2400 yr and $\sim$1600 yr, respectively;][]{Moraga2026}, and is supported by what appear to be punctures of the inner lobe system along directions corresponding to the major and minor lobe pairs.
    \item Furthermore, various lines of evidence indicate that the ejection of the major lobes predated that of the minor lobes. This evidence includes their relative widths, indicative of a longer ``inflation'' timescale for the major lobes; the apparent interaction of the major lobes with the H$_2$ halo, and the absence of such interactions for the minor lobes; and the persistence of dense knots at the minor lobe tips.
\end{itemize}

The severe misalignments of the various system elements just described --- large-scale equatorial plane oriented at inclination $i\sim$55$^\circ$, PA $\sim60^\circ$ (\S~\ref{sec:halo}); inner molecular torus/lobe system at $i \sim$25$^\circ$, PA $\sim60^\circ$ \citep[][]{Moraga2026}; major lobes at $i \sim$25$^\circ$, PA $\sim85^\circ$ and minor lobes at $i \sim-5^\circ$, PA $\sim35^\circ$ \citep[][]{Lago2016} --- make obvious that the above sequence of equatorially directed and bipolar (collimated) outflows has involved profound changes in outflow orientation. 
The presence of such multiple, misaligned outflows is essentially a defining feature of multipolar PNe \citep[e.g.,][and refs therein]{Sahai2011,Moraga2023,Kastner2022,Wen2024,Wen2026,Kastner2025b}. However, only in rare cases \citep[e.g., NGC 6302;][]{Balick2023} are the ``wandering'' directed/collimated outflows so clearly and strikingly manifested --- and their dynamical ages so well constrained --- as in case of NGC 2440. 

Various hypotheses have been proposed to explain such 
episodic, wandering collimated outflow 
behavior. Most of these models involve the formation and subsequent precession or re-orienting of jets and/or eruptions associated with a circumstellar disk orbiting a component of a binary- or multiple-star progenitor system \citep[e.g.,][]{Velazquez2012,Soker2012,Sahai2016,DeMarco2022}, although alternative scenarios merit consideration \citep[e.g., the interaction of binary angular momentum and the convection activity of the AGB primary;][]{AvitanSoker2025}. The Chandra/HRC-I imaging places stringent constraints on the mass of such an interacting companion to the PN progenitor --- i.e., $\lesssim$0.7 $M_\odot$ --- under the assumption that any such putative companion would be spun up, hence becoming magnetically active, via accretion of AGB and post-AGB progenitor mass loss (\S~\ref{sec:ChandraResults}). Meanwhile, the combined HST/WFPC2 and JWST/NIRCam imaging is inconclusive as to the possible presence of a dusty disk orbiting the PN central star and/or its putative companion (\S~\ref{sec:CSPN}). 
NGC 2440 thus joins the list of well-studied, dusty, molecule-rich bipolar/multipolar PNe \citep[e.g., NGC 6302, NGC 7027;][]{Balick2023,Moraga2023} whose rapidly evolving, jet-carved structures implicate the gravitational influence of an interacting companion star whose presence has yet to be revealed, either directly or indirectly. 

\vspace{.2in}

{\it Acknowledgements.} 
The authors thank the anonymous referee for valuable comments that improved this paper. 
Support for this research was provided by Space Telescope Science Institute grant JWST--GO--04571.001--A to RIT. Research by J.K. was further supported by NSF grant AST--2206033 to RIT.  This work is based on observations made with the NASA/ESA/CSA James Webb Space Telescope in association with program \#4571. The JWST and archival HST data were obtained from the Mikulski Archive for Space Telescopes at the Space Telescope Science Institute, which is operated by the Association of Universities for Research in Astronomy, Inc., under NASA contract NAS 5-03127 for JWST. The specific JWST and HST observations analyzed can be accessed via \dataset[doi: 10.17909/dg0s-wc98]{https://doi.org/10.17909/dg0s-wc98} and \dataset[doi: 10.17909/3g5y-m108]{https://doi.org/10.17909/3g5y-m108}, respectively. This paper employs a list of Chandra datasets, obtained by the Chandra X-ray Observatory, contained in the Chandra Data Collection \dataset[doi: 10.25574/cdc.719]{https://doi.org/10.25574/cdc.719}. This paper makes use of ALMA data associated with program \#2022.1.00401. ALMA is a partnership of ESO (representing its member states), NSF (USA) and NINS (Japan), together with NRC (Canada), NSTC and ASIAA (Taiwan), and KASI (Republic of Korea), in cooperation with the Republic of Chile. The Joint ALMA Observatory is operated by ESO, AUI/NRAO and NAOJ. The National Radio Astronomy Observatory is a facility of the National Science Foundation operated under cooperative agreement by Associated Universities, Inc. This publication made use of data products from the Two Micron All Sky Survey, which is a joint project of the University of Massachusetts and the Infrared Processing and Analysis Center/California Institute of Technology, funded by the National Aeronautics and Space Administration and the National Science Foundation.

\facility{JWST, HST, ALMA, Chandra}

\end{document}